\documentclass[aps,prx,reprint,amsmath,amssymb,groupedaddress,floatfix,longbibliography]{revtex4-2}
\usepackage{graphicx}
\usepackage{tikz}
\usetikzlibrary{arrows.meta,calc}
\usepackage{microtype}
\usepackage[hidelinks]{hyperref}
\hypersetup{pdftitle={Reconstructing finite-dimensional quantum statistics from natural probabilistic postulates},
 pdfauthor={Xiang Zhou},pdfsubject={Quantum foundations and finite-dimensional probabilistic theories}}
\newcommand{\RR}{\mathbb R}
\newcommand{\CC}{\mathbb C}
\newcommand{\HH}{\mathbb H}
\newcommand{\LL}{\mathcal L}
\newcommand{\Alg}{\mathcal A}
\newcommand{\Hil}{\mathcal H}
\newcommand{\MM}{\mathfrak M}
\newcommand{\FF}{\mathfrak F}
\newcommand{\id}{\mathrm{id}}
\newcommand{\one}{\mathbf 1}
\newcommand{\Tt}{\mathsf T}
\newcommand{\ip}[2]{\langle #1,#2\rangle}
\newcommand{\xx}{\boldsymbol{x}}
\newcommand{\av}{\boldsymbol{a}}
\newcommand{\bv}{\boldsymbol{b}}
\newcommand{\clK}[1]{\widehat K_{#1}}
\newcommand{\Rcov}{R_{\mathrm{cov}}}
\newcommand{\Rio}{R_{\mathrm{io}}}
\newcommand{\Qfin}{\mathcal Q_{\mathrm{fin}}}
\newcommand{\prodrec}{\mathop{\star}\nolimits}
\newcommand{\hsp}{H_{\mathrm{sp}}}
\newcommand{\hsh}{H_{\mathrm{Sh}}}
\newcommand{\rec}{\mathcal R}
\newcommand{\ips}{\mathrm{IPS}}
\DeclareMathOperator{\spn}{span}
\DeclareMathOperator{\conv}{conv}
\DeclareMathOperator{\cone}{cone}
\DeclareMathOperator{\Herm}{Herm}
\DeclareMathOperator{\Tr}{Tr}
\DeclareMathOperator{\tr}{tr}
\DeclareMathOperator{\Sep}{Sep}
\DeclareMathOperator{\Aut}{Aut}

\DeclareMathOperator{\Var}{Var}
\newtheorem{theorem}{Theorem}
\newtheorem{lemma}[theorem]{Lemma}
\newtheorem{proposition}[theorem]{Proposition}
\newtheorem{corollary}[theorem]{Corollary}
\newenvironment{argument}{\par\noindent\textit{Proof.}\enspace\ignorespaces}
  {\unskip\nobreak\hfill\(\square\)\par}
\definecolor{inkblue}{RGB}{30,67,98}
\definecolor{deepteal}{RGB}{0,100,94}
\definecolor{clay}{RGB}{143,68,31}
\tikzset{flow/.style={-{Latex[length=1.7mm]},draw=inkblue,line width=.64pt},
 box/.style={draw=inkblue,fill=inkblue!4,rounded corners=1.5pt,align=center,
    inner sep=4pt,line width=.5pt},
 result/.style={box,fill=deepteal!5,draw=deepteal}}

\begin{document}
\lefthyphenmin=2\relax
\righthyphenmin=3\relax
\title{Reconstructing finite-dimensional quantum statistics\texorpdfstring{\\}{ }from natural probabilistic postulates}
\author{Xiang Zhou}
\email[Contact author: ]{zhou122@mail.ustc.edu.cn}
\affiliation{Independent Researcher, Hefei, China}
\date{December 28, 2026}
\begin{abstract}
Why do correlations, steering, and entanglement admit one matrix
description? We start with normalized probabilities, registered
experiments, and finite statistical rank per system. Decomposition
into distinguishable pure records and symmetry of ordered frames
yield Jordan geometry within each sector. Composition requires
coexisting marginals, valid local records conditional on other
outcomes, and determination of the whole by joint probabilities.
We derive independent products, a real statistical tensor
isomorphism, and positivity of products of positive responses.
Two independent nonclassical inputs force complex matrix sectors
for all participants. A separate coverage assumption connects
every nonclassical type to such a participant, possibly through
classical extensions. We recover the Born rule, exact
finite-dimensional spatial Bell behaviors, and steering assemblages
for one fully calibrated trusted block. One embedding represents
all source records and preserves and reflects full separability
across a specified partition. The recovered order also transports
intrinsic static tasks.
\end{abstract}
\maketitle
\section{Introduction}\label{sec:intro}

A source sends one system to each of two laboratories. Each
laboratory chooses a setting and records an outcome. After many
runs the experimenters can estimate a table of joint probabilities.
They can ask whether shared randomness explains that table. If
one laboratory has calibrated its apparatus, they can ask a
different question about the same runs. Which states does it assign
to its system when the other laboratory announces an outcome?
With a full description of the source they can ask a third
question. Could the preparation itself be a mixture of independent
preparations?

A single source can give three quite different answers. Its table
can have a simple classical explanation even when the conditional
states demonstrate steering and the source is entangled
\cite{Brunner,WJD07,Werner}. We give such an example in
Sec.~\ref{sec:source}. In quantum theory the three calculations start
from the same density operator. The probability table retains
numbers, the calibrated experiment retains a family of weighted
states, and the last question retains the entire state together with
its subsystem labels.

Why should these different kinds of evidence fit into one matrix
description? In the usual formulation, complex amplitudes, the
state space, and the Born rule enter before one calculates the first
probability. One can reverse the question. Suppose all we are given
about a preparation is the probability it assigns to each outcome
of each test, together with the identities of the systems and tests
in a joint experiment. What properties of those records would
force the quantum description? A common statistical structure
would explain why the geometry that constrains correlations
also governs discrimination, entropy, joint measurability,
and contextuality.

We call this part of the theory \emph{quantum statics}. It concerns
which records exist, how tests evaluate them, and how the records
of several systems fit together. It is useful to settle these questions
before choosing a law of motion. For instance, the probabilities
of a joint experiment determine the statistics conditioned on an
announcement. Several distinct mechanisms for updating a physical
system can give those same statistics. A derivation at the level of
records can identify exactly which conclusions survive this freedom.

Reconstructions of quantum theory have given physical accounts of
the state space in terms of information capacity and reversible
transformations \cite{Hardy01,MM11}, purification and operational
composition \cite{CDP11}, and the geometry of distinguishable
states \cite{BMU14,BH20}. Other approaches start from the correlations
of ideal measurements \cite{Cab26}, the entropy of physical observables
\cite{AOU26}, or inference about the past \cite{OU26}.
Here a Minimal Probability Environment (MPE) supplies normalized
probabilities. A Minimal Task Language ($\mathrm{MTL}_0$) identifies
the systems, tests, events, and registered joint experiments
to which they refer. We restrict attention to finite statistical
rank for each system. This leaves open even whether all ordinary
mixtures of records exist.

Our three postulates address different physical questions.
\emph{Decomposition} specifies the full state space through
actual mixtures of perfectly distinguishable pure alternatives.
\emph{Symmetry} gives ordered frames of equal length the same
statistical status within an irreducible sector. Together they
give the hypotheses of the Barnum--Hilgert classification
\cite{BH20} on each sector. The result is a direct sum of
Euclidean Jordan algebras, still allowing alternatives to
complex quantum theory.

\emph{Composition} specifies how records fit together in a
registered experiment. Any prescribed local records must be
possible together as marginals of one source. For each site,
fixing the other sites' settings and outcomes must give one
valid weighted record for all tests at that site. The full
set of joint probabilities must distinguish records of the
source. There is no product formula in these requirements.
Yet if a marginal is pure, conditioning cannot split it into
distinct records. Starting with pure marginals and taking
mixtures, we obtain every independent product. The same
probability conditions also give a real tensor description
of the statistics.

The main mathematical issue is easiest to see with a score.
A laboratory can subtract two measured probabilities and find
that the difference is always nonnegative on its preparations.
Two laboratories can evaluate the product of two such scores by
expanding it into a signed sum of joint probabilities. Why must
the sum be nonnegative on a \emph{correlated} preparation?
Positivity of each observed frequency gives no termwise argument.
Conditioning on a raw event controls a score at the
other laboratory. It gives no immediate prescription for
conditioning on a signed combination of events.

We show how the geometry of the whole answers this question.
A local positive
response on an extreme ray singles out a face of the composite.
Product records with the local maximizing record fixed span
the corresponding Jordan corner. Intersecting these corners
recovers the local ordered spaces inside the whole. Their
structure then fixes the trace pairing on independent records. This yields positivity for \emph{all} products of positive
responses, a familiar starting condition for probabilistic
composites \cite{Plavala23,BUW23,AOU26,OU26}.

The number of distinguishable alternatives and the number of
independent probability coordinates both multiply. Comparing
these counts in a common sector of the whole selects complex
matrices as soon as two independent inputs are nonclassical.
A separate coverage assumption, R, is needed for our passage
to \emph{all} systems. Each connected component of nonclassical
statistical types must contain a participant in such an
experiment. A classical label can link other types to it,
because adding the label repeats an ordered space without
changing its sector geometries. We prove that this condition
is strictly weaker than requiring a nonclassical partner for
each type.

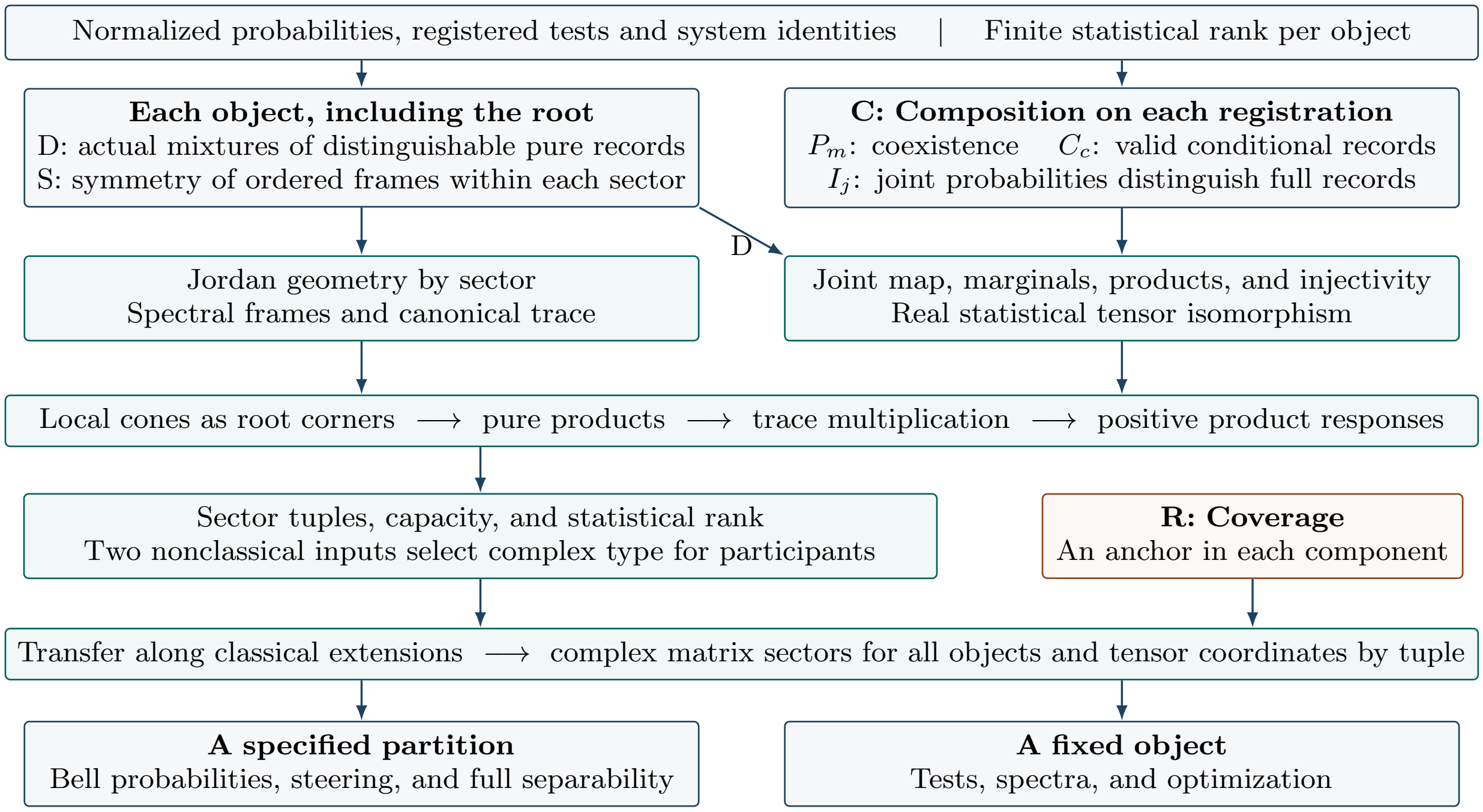
\begin{figure*}[t]
\centering
\begin{tikzpicture}[x=1cm,y=1cm,font=\small]
\node[box,text width=15.95cm] (raw) at (0,0)
 {Normalized probabilities, registered tests and system identities
 \quad $\vert$ \quad Finite statistical rank per object};
\node[box,text width=7.15cm] (single) at (-4.19,-1.27)
 {\textbf{Each object, including the root}\\
 D: actual mixtures of distinguishable pure records\\
 S: symmetry of ordered frames within each sector};
\node[box,text width=7.15cm] (joint) at (4.19,-1.27)
 {\textbf{C: Composition on each registration}\\
 $P_m$: coexistence \quad $C_c$: valid conditional records\\
 $I_j$: joint probabilities distinguish full records};
\node[result,text width=7.15cm] (geom) at (-4.19,-2.93)
 {Jordan geometry by sector\\
 Spectral frames and canonical trace};
\node[result,text width=7.15cm] (prod) at (4.19,-2.93)
 {Joint map, marginals, products, and injectivity\\
 Real statistical tensor isomorphism};
\node[result,text width=15.95cm] (corners) at (0,-4.28)
 {Local cones as root corners $\ \longrightarrow\ $ pure products
 $\ \longrightarrow\ $ trace multiplication $\ \longrightarrow\ $ positive product responses};
\node[result,text width=9.78cm] (select) at (-2.88,-5.55)
 {Sector tuples, capacity, and statistical rank\\
 Two nonclassical inputs select complex type for participants};
\node[box,draw=clay,fill=clay!4,text width=4.35cm] (cov) at (5.63,-5.55)
 {\textbf{R: Coverage}\\An anchor in each component};
\node[result,text width=15.95cm] (matrix) at (0,-6.85)
 {Transfer along classical extensions $\ \longrightarrow\ $
 complex matrix sectors for all objects and tensor coordinates by tuple};
\node[box,text width=7.15cm] (tasks) at (-4.19,-8.06)
 {\textbf{A specified partition}\\
 Bell probabilities, steering, and full separability};
\node[box,text width=7.15cm] (intrinsic) at (4.19,-8.06)
 {\textbf{A fixed object}\\
 Tests, spectra, and optimization};
\foreach \v/\w in {single/geom,joint/prod}{
 \draw[flow] (raw.south -| \v)--(\v.north);
 \draw[flow] (\v)--(\w);
 \draw[flow] (\w.south)--(corners.north -| \w);
}
\draw[flow] (single.south east) -- node[below,inner sep=1pt] {D} (prod.north west);
\draw[flow] (corners.south -| select)--(select.north);
\foreach \v in {select,cov}{\draw[flow] (\v.south)--(matrix.north -| \v);}
\foreach \v in {tasks,intrinsic}{\draw[flow] (matrix.south -| \v)--(\v.north);}
\end{tikzpicture}
\caption{\label{fig:route}The forward reconstruction. Decomposition
enters both branches. The argument for products and injectivity
uses no Jordan classification. The two branches meet in the
corner argument. Only the passage from anchors to all objects
uses the separate coverage assumption R.}
\end{figure*}

We obtain complete finite direct sums of complex matrix state
spaces, including classical systems, and a spatial tensor
representation on each tuple of sectors. We can represent a
whole registered experiment even when the matrix coordinates on different tuples cannot be
chosen consistently. This representation yields the exact finite-dimensional Bell
set and steering assemblages with one fully calibrated trusted
block, as well as a faithful representation of full states
preserving and reflecting separability across a specified partition.
More generally, a single ordered-space isomorphism transports
intrinsic static tasks, preserving their feasible sets and
objective values. We illustrate this universality with seven
examples in uncertainty, state discrimination, fidelity, entropy,
measurement compatibility, maximum-entropy inference, and
contextuality. These standard results illustrate the reach of a single
probabilistic foundation.
Figure~\ref{fig:route} summarizes the proof dependencies.

\section{A minimal probabilistic setting}\label{sec:records}

To see how little a probability table specifies, consider a binary
test with probability $t$ of outcome 1. The three possible
preparation domains $\{0,1\}$, $(0,1)$, and $[0,1]$ have exactly
the same bounds on every affine score when expressed as an
infimum and a supremum. The first lacks intermediate
preparations, the second lacks both endpoints, and the third
contains them all. A convex closure is a useful object for
calculation. Keeping track of the original records lets us ask
whether a preparation attaining a bound actually exists.

\subsection{Data, identities, and scope}

In the Minimal Probability Environment (MPE), an object $X$
has nonempty sets of preparation labels $\mathcal S_X$ and raw
tests $\mathcal X_X$. Each $x\in\mathcal X_X$ has a finite nonempty
outcome set $\mathcal O_{X,x}$. The data satisfy
\begin{equation}
 p_X(a|s_0,x)\geq0,\qquad
 \sum_{a\in\mathcal O_{X,x}}p_X(a|s_0,x)=1
 \label{eq:data}
\end{equation}
for every preparation $s_0$ and test $x$. An actual record is
realized by at least one label in this model. This definition
concerns probabilities, independently of sampling errors or the
ability to call up a preparation on demand.

The Minimal Task Language ($\mathrm{MTL}_0$) identifies
objects, their distinct instances, preparations, tests, outcomes,
and registered direct composites
\begin{equation}
 (X_1,\ldots,X_n)\longrightarrow Z,\qquad 1\leq n<\infty .
 \label{eq:register}
\end{equation}
The inputs have distinct, independent physical identities.
Independence here concerns the identity of the inputs. Their
joint probabilities may be correlated. We derive the existence
of records with factorized statistics in Sec.~\ref{sec:interface}.
For every tuple of raw local tests there is a specified raw test on the whole, called the \emph{root} $Z$, with
the corresponding outcome tuples. The root may have other tests.
A selected experiment uses a subset of the catalog. It cannot
redefine statistical equality on the full catalog. No rule for
regrouping inputs, identifying preparations in separate tasks, or
combining overlapping blocks is implicit in Eq.~\eqref{eq:register}.

We identify preparations with identical probabilities on the full
catalog and put
\begin{align}
 s(s_0)&=\bigl(1,(p_X(a|s_0,x))_{x,a}\bigr),\nonumber\\
 K_X&=\{s(s_0):s_0\in\mathcal S_X\},\quad
 V_X=\spn_{\RR}K_X .
 \label{eq:records}
\end{align}
We write $s$ for a record. Our scope condition is finite
\emph{statistical rank} $v_X=\dim_{\RR}V_X$ for each object,
including each root. The ranks may be uniformly bounded or
vary without bound. The sets of objects, preparations, and raw
tests may be infinite. Target experiments have finite nonempty
sets of settings and outcomes. This setting specifies no
Hilbert space, Born rule, Jordan product, tensor rule,
purification, or physical transformations.

\subsection{The mathematical state and response spaces}

The first coordinate is the mass functional $u_X$. The outcome
coordinates $e_{a|x}$ are linear functionals on $V_X$ and sum
to $u_X$ for each $x$. They separate vectors, so finite rank gives
\begin{equation}
 \LL_X=\spn_{\RR}\{e_{a|x}\}_{a,x}=V_X^* .
 \label{eq:dual}
\end{equation}
Every response $f\in\LL_X$ thus has an expression as a finite
linear combination of probabilities. The coefficients can have
either sign. Different expressions may describe the same response.

Define the mathematical envelope and the two cones by
\begin{align}
 \clK X&=\overline{\conv K_X},\qquad C_X=\cone(\clK X),\nonumber\\
 C_X^*&=\{f\in V_X^*: f(s)\geq0\ \text{for all }s\in C_X\}.
 \label{eq:cones}
\end{align}
The conic hull uses finite nonnegative sums. A finite basis of
probability coordinates bounds $K_X$. Its envelope is compact,
spans the mass-one hyperplane affinely, and is a base for the
closed, pointed, generating cone $C_X$. Indeed, the mass of
$t s$ with $t\geq0$ and $s\in\clK X$ is $t$, so any converging
sequence in the cone has bounded coefficients and a convergent
subsequence of base points. Only zero has zero mass in the cone.

Write $\leq$ for the order induced by the relevant cone.
A mathematical effect satisfies $0\leq f\leq u_X$.
The family $\MM_X$ of mathematical tests consists of all finite
nonempty lists of positive responses summing to $u_X$, allowing
zero outcomes. An effect is \emph{sharp} if it is extreme in
$[0,u_X]$. A test is \emph{fine grained} if every nonzero outcome
generates an extreme ray of $C_X^*$. Every raw test is a
mathematical test. Taking the full interval for calculations
grants no extra apparatus to a laboratory.

A pure record is an extreme point of $\clK X$. A mathematical
pure frame is a nonempty ordered list $F=(p_1,\ldots,p_m)$ of pure
records distinguished by one mathematical test, so
$f_i(p_j)=\delta_{ij}$. We distinguish three families,
\begin{align}
 \FF_X^{\rm math}&=\{\text{mathematical pure frames}\},\nonumber\\
 \FF_X&=\{F\in\FF_X^{\rm math}:p_j\in K_X\ \forall j\},\nonumber\\
 \FF_X^{\max}&=\{F\in\FF_X^{\rm math}:|F|=r_X\},
 \label{eq:frames}
\end{align}
where $r_X=\max_{F\in\FF_X^{\rm math}}|F|$ is the
\emph{capacity}. The second family consists of actual pure
frames and the third of complete pure frames. The distinguishing test
makes a frame linearly independent. In particular
$1\leq r_X\leq v_X$. We use \emph{complete} for greatest length.

\subsection{Sectors and complete statistical types}

The cone itself tells us which alternatives can carry an ordinary
classical label. Write
\begin{equation}
 C_X=\bigoplus_\alpha C_{X,\alpha},\qquad
 V_X=\bigoplus_\alpha V_{X,\alpha}.
 \label{eq:sectors}
\end{equation}
Here $V_{X,\alpha}=\spn C_{X,\alpha}$ has dimension
$v_{X,\alpha}$. The summands are nonzero indecomposable cones. We call them
\emph{sectors}. To prove existence, split any decomposable cone
and continue in lower dimensions. Each summand is closed as the
intersection with its span. For uniqueness, a direct-sum projection
$P$ and its complement are positive. On an extreme ray generated
by $x$, the decomposition $x=Px+(I-P)x$ and idempotence give
$Px=x$ or $0$. Any two such projections commute on these rays,
which span the space by compactness of the base and finite
dimensionality. Their products give a common refinement. Thus
indecomposable decompositions agree up to permutation.

Suppress $X$ when unambiguous. The sector base
$K_\alpha=C_\alpha\cap\{u_X=1\}$ is an exposed face of $\clK X$.
Let $u_\alpha$ be the restricted mass and $U_\alpha$ its zero
extension to the other sectors. Then
\begin{equation}
 s=\sum_\alpha q_\alpha s_\alpha,\qquad
 q_\alpha=U_\alpha(s),\qquad s_\alpha\in K_\alpha
 \label{eq:weights}
\end{equation}
holds for each $s\in\clK X$ with unique weights and unique
positive-weight components.
The weights sum to one. Sector tests can be combined by zero
extension. A sector is nonscalar if $v_{X,\alpha}>1$. Its capacity
$r_{X,\alpha}$ uses its own base and mathematical tests.

A complete statistical isomorphism $A:V_X\to V_Y$ is a
mass-preserving real linear bijection taking $K_X$ onto $K_Y$
and respecting declared raw event correspondences. Responses
travel by $(A^{-1})^*$, so the pairing $f(s)$ is unchanged.
Here $*$ denotes the real algebraic dual. Closing the declared
isomorphisms under identities, inverses, and composition defines
the \emph{complete statistical types}. Equal statistical ranks,
capacities, or abstract matrix representations alone give no
such identification. A type identification
transfers a representation of the entire statistical space.
Instances remain distinct and any joint experiment requires
its own registration.

\section{The postulates and the coverage assumption}\label{sec:post}

Decomposition (D) specifies which records exist. Symmetry (S)
relates the frames in which they can be distinguished.
Composition (C) connects a joint experiment to its inputs.
We call these three postulates DSC. A separate assumption R
specifies how widely such experiments occur in the family
of systems.

\subsection{Decomposition}

A frame of distinguishable pure records provides a simplex of
ordinary probability mixtures. In the record $\sum_j t_jp_j$,
the weights $t_j$ are the probabilities of the distinguishing
mathematical test, so they can be recovered from that record.
Purity excludes a further nontrivial convex decomposition of
an individual alternative within the envelope. The physical
motivation is classical random selection among these alternatives.
D concerns the existence of the resulting records. It leaves the
implementation of any randomization procedure open.

\emph{D.} For every object, the actual records are exactly the
mixtures of actual perfectly distinguishable pure alternatives and
exhaust the mathematical envelope,
\begin{equation*}
 K_X=\clK X=\bigcup_{F\in\FF_X}\conv F .
 \tag{D}\label{post:D}
\end{equation*}
The two equalities specify one state space. The first makes every
point of the envelope actual. The second gives each such point a
spectral decomposition in some actual pure frame. It need
not be a complete frame. The distinguishing test can be
mathematical. In the binary example
of Sec.~\ref{sec:records}, only the closed interval meets both
requirements. In general D makes $\FF_X=\FF_X^{\rm math}$.
It leaves open both the number of frames and the number of ways
to describe a given record. For example, an interval has just
one pair of pure endpoints up to order. In a Euclidean ball all
diameters distinguish their endpoints by affine effects, and
their midpoints give the same record. The ball and the simplex
both admit D. Uniqueness of the multiset of spectral weights,
including zeros, will require the geometry of Sec.~\ref{sec:geometry}.

\subsection{Symmetry}

A choice between several alternatives includes information about
their relations. Even if every pure record can be sent to any
other, there might be inequivalent ways of adjoining a second
distinguishable record to the first. Requiring equivalence of
whole lists tests this possibility. Ordering the list asks that
the correspondence respect each specified alternative.

\emph{S.} In every sector of every object, for each $m\geq1$
with a nonempty family $\FF_{\alpha,m}$ of ordered pure frames
of length $m$ defined by mathematical sector tests,
\begin{equation*}
 \Aut_{\rm aff}(K_\alpha)\ \text{acts transitively on }\
 \FF_{\alpha,m}.
 \tag{S}\label{post:S}
\end{equation*}
For any two such frames a single affine automorphism of the
sector takes the first to the second term by term. Empty frame
families impose no condition. This symmetry is intrinsic to
the statistics. We assume neither a physical implementation
of the automorphism nor its extension to a physical
transformation of a composite.

Why impose symmetry within a sector? A preparation may carry a
classical flag telling us whether a source emitted a system or
the apparatus recorded a null event. A singleton sector for the
null event can coexist with a ball of states in the other sector.
Their pure records have different statistical surroundings.
Requiring a symmetry between the sectors would already exclude
this elementary mixture of classical and nonclassical information.
In a classical simplex every sector is a ray and S is automatic.

\subsection{Composition}\label{sec:C}

Imagine two laboratories comparing their records. Can one
source reproduce both local records? If one laboratory selects
runs by a reported outcome, do the frequencies predicted for
the other laboratory still fit one of its possible records?
Finally, what could a test of the whole reveal beyond the
complete list of joint probabilities? These questions concern
the same relationship between the whole and its parts.

\emph{C.} Independent physical systems form a complete and
compatible joint probabilistic structure. For each registered
direct composite~\eqref{eq:register}, write $p_Z(\av|\xx,s)$ for
the raw probability of the outcome tuple $\av$ at settings
$\xx$ on a root record $s$. Abbreviate $X_i$ by $i$ in
subscripts, and let $-i$ denote all inputs except $i$. We
require the following three properties.

\emph{Existence.} For every $(s_i)_i\in\prod_i K_i$ there is
one $s\in K_Z$ such that
\begin{equation*}
 \sum_{\av_{-i}}p_Z(\av|\xx,s)=p_i(a_i|x_i,s_i)
 \quad\forall\,i,\xx,a_i .
 \tag{$P_m$}\label{post:Pm}
\end{equation*}
The same source record must work for all choices of settings.
Only the marginals are prescribed. For instance, two fair
binary marginals permit both perfectly correlated and
independent outcomes.

\begin{figure}[tb]
\centering
\begin{tikzpicture}[x=1cm,y=1cm,font=\footnotesize]
\node[inkblue] at (1.84,2.04) {\textbf{One local record}};
\node[inkblue] at (6.10,2.04) {\textbf{Joint slice at fixed $b,y$}};
\foreach \a/\b/\c/\d in {1/1/.75/.25,2/0/.5/.5}{
 \node at (.23,\b+.31) {$x_{\a}$};
 \fill[deepteal!85] (.64,\b) rectangle ++({3*\c},.62);
 \fill[inkblue!12] ({.64+3*\c},\b) rectangle ++({3*\d},.62);
 \node[white] at ({.64+1.5*\c},\b+.31) {$\c$};
 \node at ({3.64-1.5*\d},\b+.31) {$\d$};
 \draw[flow] (3.84,\b+.31)--node[above] {$\times w$} (4.92,\b+.31);
 \fill[deepteal!85] (5.15,\b) rectangle ++({1.5*\c},.62);
 \fill[inkblue!12] ({5.15+1.5*\c},\b) rectangle ++({1.5*\d},.62);
 \draw[inkblue!55,dashed] (6.65,\b) rectangle ++(1.5,.62);
}
\draw[inkblue!45] (6.65,-.12)--(6.65,1.72);
\node at (2.14,-.37) {Total probability $1$};
\node at (6.65,-.37) {Total weight $w=1/2$};
\end{tikzpicture}
\caption{\label{fig:slices}Conditioning in a two-input experiment.
The two shades denote the two outcomes of each test at the
first site. Fixing outcome $b$ of test $y$ at the second site
selects the same fraction of runs for both settings. The
solid portions must reproduce one weighted local record across
the entire catalog.}
\end{figure}
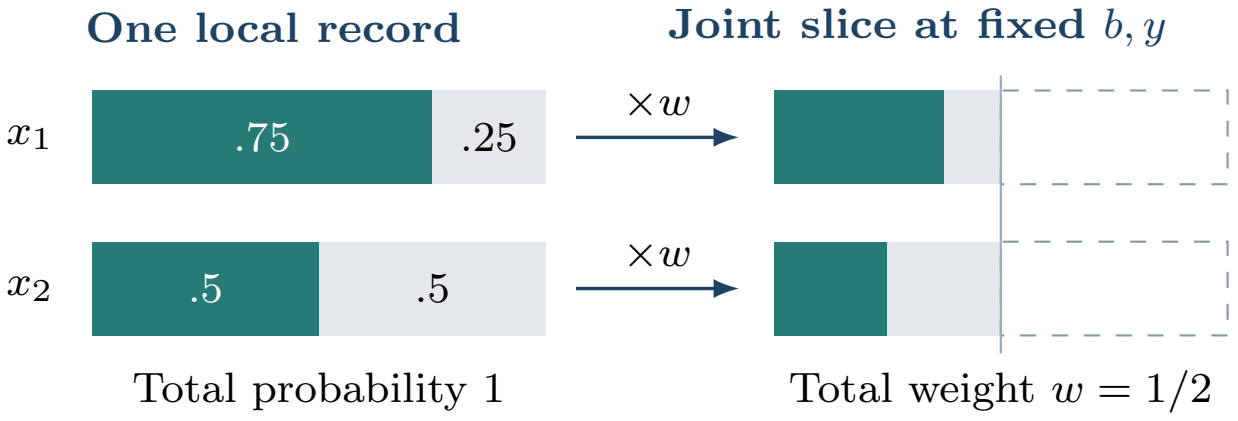

\emph{Compatibility.} For every $s\in K_Z$, every $i$, and
every fixed raw event $(\xx_{-i},\av_{-i})$ at the other inputs,
there are $w\geq0$ and $s_i\in K_i$ such that
\begin{equation*}
 p_Z(\av|\xx,s)=w\,p_i(a_i|x_i,s_i)
 \quad\forall\,x_i,a_i .
 \tag{$C_c$}\label{post:Cc}
\end{equation*}
Both $w$ and $s_i$ may depend on the source and the other
inputs' events. Neither may depend on $x_i$ or $a_i$.
Summing over $a_i$ gives the probability $w\in[0,1]$ of the
selected event. At zero weight the whole slice vanishes and
any local record works. This is static conditioning. It
specifies no physical update after a measurement.
Figure~\ref{fig:slices} illustrates the common weight.

\emph{Uniqueness.} For any $s,t\in K_Z$,
\begin{equation*}
 \begin{gathered}
 p_Z(\av|\xx,s)=p_Z(\av|\xx,t)\quad\forall\,\xx,\av\\
 \Longrightarrow\quad s=t .
 \end{gathered}
 \tag{$I_j$}\label{post:Ij}
\end{equation*}
The joint probabilities must determine even the probabilities
of additional root tests. Single-input marginals need not do
so. Equality refers to full records, and several preparation
labels may realize the same record.

Together these clauses relate the possible local data, their
conditional interpretation, and their ability to distinguish
records of the whole. We use PCI as shorthand for
$P_m,C_c,I_j$. Their common physical purpose leaves them
logically distinct.

\subsection{Nonclassical composition coverage}\label{sec:R}

Postulate C constrains each registered experiment. A separate
question is which experiments exist. Call a complete statistical
type \emph{nonclassical} if it has at least one nonscalar sector.
This criterion uses only the probability cone. Form an undirected
graph $G$ on all such types. Join two distinct vertices whenever
both types occur in one registration, as inputs or output.
Here and throughout, D and S apply to all objects in scope,
including roots, and C applies to every registration.

A \emph{nontrivial nonclassical composite} has at least two
independent nonclassical input instances. They may have the
same type. Every nonclassical type occurring in this composite,
including the output type if nonclassical, is an \emph{anchor}.
Our global reconstruction assumption is
\begin{equation*}
 \text{Each component of $G$ contains an anchor.}
 \tag{R}\label{post:R}
\end{equation*}
Connectivity means reachability by a finite path. An isolated vertex forms a component and
the empty graph satisfies R. A declared complete statistical
isomorphism transfers a result to another instance of a type.
No additional edge results merely from equality of dimensions.

R is an existence assumption on the family. A type may reach
an anchor by way of a classical flag. R allows types with no direct nonclassical partner and roots
that occur only as outputs. It requires no universal pairing
rule or alternative grouping of the inputs. Section~\ref{sec:propagate}
explains why these indirect connections suffice.

\subsection{From probabilities to linear maps}\label{sec:interface}

A laboratory may express the same score as two different
linear combinations of raw outcome probabilities. Can it use
either expression in a joint experiment? The requirement in
\eqref{post:Cc} that one conditional record work for \emph{all}
local tests answers this question. We first derive four
properties, denoted L, E, P, and I. The derivation uses no
symmetry or coverage.

\begin{lemma}[Joint responses]\label{lem:descent}
Under \eqref{post:Cc} joint tests
preserve all local linear relations (L). Their marginal maps
are positive (E), and the raw joint statistics are nonsignaling.
\end{lemma}
\begin{argument}
Let $\widetilde{\LL}_i$ be the free real space on the raw events
$(x_i,a_i)$, with finite support. Evaluation defines the quotient
$\kappa_i:\widetilde{\LL}_i\to\LL_i$. Extend the registered joint
outcomes multilinearly on these free spaces to obtain
$\widetilde T:\prod_i\widetilde{\LL}_i\to\LL_Z$.
Fix the events at the other sites and a root record $s$.
Write $q_i=w s_i\in C_i$ for the weighted record supplied by
\eqref{post:Cc}. For any relation $\sum_k c_k e_{a_k|x_k}=0$
at site $i$, we have
\begin{align}
 &\sum_k c_k p_Z(a_k,\av_{-i}|x_k,\xx_{-i},s)\nonumber\\
 &\hspace{20mm}=\sum_k c_k e_{a_k|x_k}(q_i)=0 .
 \label{eq:relations}
\end{align}
Here the displayed local event occupies slot $i$. Since $K_Z$
spans $V_Z$, the joint response vanishes. By multilinearity
this holds for arbitrary other arguments. Thus $\widetilde T$
vanishes whenever any argument belongs to $\ker\kappa_i$ in
its slot. This is L. Passing to each quotient now gives the
unique linear map and its dual
\begin{align}
 T &: \bigotimes_i\LL_i\longrightarrow\LL_Z,\nonumber\\
 \iota_Z=T^* &: V_Z\longrightarrow\bigotimes_i V_i .
 \label{eq:T}
\end{align}
Statistical tensors are over $\RR$ and retain input order.
We use finite-dimensional duality, with empty tensor space
$\RR$ and empty product one.

Summing a raw joint test gives $T(\bigotimes_i u_i)=u_Z$.
Thus $\iota_Z$ preserves mass. Summing outcomes on any subset
inserts the corresponding units, independently of the settings
there. This proves nonsignaling. Define $\pi_i:V_Z\to V_i$ by
\begin{equation}
 f_i(\pi_i s)=T(u_1\otimes\cdots\otimes f_i
                   \otimes\cdots\otimes u_n)(s).
 \label{eq:marginal}
\end{equation}
Fix the other settings. Evaluating on all local raw events,
which separate vectors, gives
\begin{equation}
 \pi_i s=\sum_{\av_{-i}}q_i(\av_{-i})\in C_i
 \qquad(s\in K_Z).
 \label{eq:qsum}
\end{equation}
The sum has mass one and hence belongs to $\clK i$, or to
$K_i$ under D. Taking convex combinations, limits, and
nonnegative multiples proves E, $\pi_i(C_Z)\subseteq C_i$.
\end{argument}

\begin{lemma}[Products and separation]\label{lem:products}
Under D and \eqref{post:Cc}, existence \eqref{post:Pm} supplies
actual records with arbitrary product statistics (P), and
uniqueness \eqref{post:Ij} makes $\iota_Z$ injective (I).
\end{lemma}
\begin{argument}
Choose pure records $p_i$, actual by D. By \eqref{post:Pm} one
$s\in K_Z$ realizes all these marginals. Each sum in
Eq.~\eqref{eq:qsum} equals $p_i$, which generates an extreme ray.
Every summand is therefore its mass times $p_i$. At fixed
settings let $P(\av)=p_Z(\av|\xx,s)$ and
$P_i(a_i)=e_{a_i|x_i}(p_i)$. For every $i$,
\begin{equation}
 P(\av)=P_i(a_i)\sum_{b_i}P(b_i,\av_{-i}).
 \label{eq:factor}
\end{equation}
First split off site 1. Sum the identity for site 2 over
site 1 to split site 2 from the remaining marginal. Continuing
in this way gives $P(\av)=\prod_i P_i(a_i)$, even on zero
branches. This holds at every setting. Equation~\eqref{eq:dual}
then gives $\iota_Z(s)=\bigotimes_i p_i$.

For mixed marginals use D at each input to expand their
product into a convex combination of pure products.
D at the root realizes the corresponding mixture of the
chosen joint records. Scaling proves the cone form of P,
\begin{equation}
 C_{\min}:=\cone\{\textstyle\bigotimes_i x_i:x_i\in C_i\}
        \subseteq\iota_Z(C_Z).
 \label{eq:min}
\end{equation}
No selection of a unique witness was needed for P.

For I take $v\in\ker\iota_Z$. Mass preservation implies
$u_Z(v)=0$. By D the root base is actual and has a relative
interior point $s_0$ in the mass-one hyperplane. For sufficiently
small $\epsilon>0$, both $s_0+\epsilon v$ and $s_0-\epsilon v$
are actual and give identical joint probabilities. Condition
\eqref{post:Ij} identifies them, so $v=0$.
\end{argument}

There is still a positivity question. Condition \eqref{post:Cc}
allows selection on \emph{raw} events. A mathematical effect may
involve signed combinations of these events. Write
\begin{equation}
 C_{\max}=\{w\in\textstyle\bigotimes_i V_i:
 (\bigotimes_i f_i)(w)\geq0\ \ \forall f_i\in C_i^*\}.
 \label{eq:max}
\end{equation}
To put $\iota_Z(C_Z)$ inside this cone, we will use the
geometry of the whole. This step also supplies the converse
to the two lemmas (Sec.~\ref{sec:equiv}).

\section{The geometry of one record space}\label{sec:geometry}

Within one frame D gives an ordinary simplex. The issue is how
the different simplices fit together. A classification of convex
sets answers this question once we identify the correct domain
for its symmetry hypothesis.

\begin{proposition}[Statistical geometry]\label{thm:geometry}
Under D and S, each $V_X$ admits a mass-preserving order
isomorphism to a Euclidean Jordan algebra
$J_X=\bigoplus_\alpha J_{X,\alpha}$ with cone of squares
$J_X^+$. Each summand is scalar or simple. The image of $K_X$
is the entire trace-one base of $J_X^+$.
\end{proposition}
\begin{argument}
A decomposition of a record in the face $K_\alpha$ has all its
positive-weight terms in that face. Restrict a distinguishing
test to the sector and merge any outcomes of discarded terms
into a retained outcome. This proves spectrality there, meaning
that each point belongs to the convex hull of a frame. Conversely
sector decompositions and zero-extended tests combine using
Eq.~\eqref{eq:weights}. Thus D amounts to actual completeness and
sectorwise spectrality.

The mathematical effect interval on each compact base is its
full set of affine functions into $[0,1]$, since such functions
extend homogeneously to its span. Condition S gives strong
symmetry in exactly this geometry. Theorem 3.5 of Barnum and
Hilgert \cite{BH20} classifies a spectral, strongly symmetric
compact convex body as a simplex or the normalized state space
of a simple Euclidean Jordan algebra. An indecomposable
simplicial cone is a ray. Extend each affine identification
linearly using mass, and take their direct sum.
\end{argument}

An order isomorphism here is a linear bijection positive in
both directions. We recall the few features of the Jordan
description that enter the proof \cite{Faraut,BH20}. A Euclidean
Jordan algebra (EJA) has a commutative product $\circ$ satisfying
$x^2\circ(x\circ y)=x\circ(x^2\circ y)$ and an associative
positive inner product. In Hermitian matrices
$x\circ y=(xy+yx)/2$. This example is useful for intuition
before the type of the algebra is known.

Write $\one$ for the unit, and call an idempotent a projection.
Minimal nonzero projections, or atoms, have canonical trace one.
They are precisely the normalized pure states. A complete set of
orthogonal atoms summing to $\one$ is a Jordan frame. Every element
has a spectral resolution $x=\sum_a x_a p_a$ in such a frame.
The multiset of coefficients is unique, $\tr x=\sum_a x_a$,
and positivity means that every $x_a$ is nonnegative.
The pairing
\begin{equation}
 \ip{x}{y}=\tr(x\circ y)
 \label{eq:traceJ}
\end{equation}
is self-dualizing. We now use it to represent responses in $J_X$,
with $u_X$ represented by $\one_X$. This identification depends
on the recovered geometry.

For the full mathematical effect space, pure frames are
precisely ordered sublists of Jordan frames
\cite[Lemma 3.3]{BH20}. Appendix~\ref{app:faces} gives the
argument for direct sums. Thus the mathematical capacity is the
Jordan rank, without requiring an implementation of every
distinguishing test.
The sharp effects are projections and the nonzero outcomes of a
fine-grained test are positive multiples of atoms. In particular
the meaningful spectrum of a record includes the zeros needed
to complete its frame.

One more fact links this language to probability. The states
on which a projection $Q$ is certain form the normalized base
of the positive cone in the \emph{corner}
\begin{equation}
 J_1(Q)=\{x:Q\circ x=x\}=\spn[0,Q].
 \label{eq:corner}
\end{equation}
For matrices this is the space of Hermitian operators supported
on the range of $Q$. For a general effect the states of certainty
are supported in the corner for its spectral value one.
Appendix~\ref{app:faces} gives the face arguments used below.

\section{From marginals to positive products}\label{sec:composites}

We can now combine independent records and take valid
marginals. But why should a product of positive local scores
stay positive on a correlated source? The key is to examine
the records of the whole for which a local prediction is
certain. Until Sec.~\ref{sec:equiv} we assume just the mathematical
properties L, I, P, and E of a registration, together with the
geometry specified at each step. Here P means precisely the
cone inclusion in Eq.~\eqref{eq:min}.

\subsection{Two tensor maps}\label{sec:tensors}

We work with one registration~\eqref{eq:register}. Summing a
complete joint test and using L gives
$T(\bigotimes_i u_i)=u_Z$, so $\iota_Z$ preserves mass. By I
it is injective. By P its image contains all products of local
base points, which span the real tensor space. Thus it is a
bijection. Define
\begin{equation}
 \star=\iota_Z^{-1},\qquad
 \prodrec_i x_i=\star(\textstyle\bigotimes_i x_i),\qquad
 v_Z=\prod_i v_i .
 \label{eq:star}
\end{equation}
For $s_i\in\clK i$ the product belongs to $\clK Z$ and has
marginals $s_i$. With E this gives $\pi_i(C_Z)=C_i$.
Consequently the lifts $L_i=\pi_i^*:\LL_i\to\LL_Z$ are
positive unital injections. All statements so far hold for
the envelopes using L, I, P, and E alone. Actual attainment
of the products follows from D at the root.

The two maps $T$ and $\star$ have opposite constructions.
One combines responses. The other inverts the map that reads
joint probabilities from a record. We will prove that their
coordinates agree under the trace pairing. Assuming this
agreement now would assume much of what we seek to explain.

\subsection{Certainty at one input}

The next argument needs a Jordan representation of the root
cone with mass equal to the canonical trace. Until the end of
the next subsection we allow arbitrary local cones with the
compact bases of Sec.~\ref{sec:records}. This separates the role
of the geometry of the whole from that of the inputs.

\begin{lemma}[Lifting an extreme ray]\label{lem:ray}
Assume L, I, P, and E for a registered composite and an EJA
representation of the root with canonical trace as mass.
The local cones need not be Jordan cones.
Let $0\ne f\in C_j^*$ generate an extreme ray. Normalize $f$
to have maximum one on $\clK j$. Its maximizer $q$ is unique,
$Q=L_j f$ is a projection in root trace coordinates, and
\begin{equation}
 J_1(Q)=W_j
 =\star\left(\RR q\otimes\bigotimes_{i\ne j}V_i\right),
 \label{eq:Wj}
\end{equation}
where $q$ occupies slot $j$.
\end{lemma}
\begin{argument}
The maximum exists and is positive by compactness and spanning.
Choose any maximizer $q$. We have $0\leq Q\leq\one_Z$ by E.
Fix normalized records $s_{-j}$ in the other input envelopes.
For any $0\leq g\leq Q$, P and the marginal identity give
\[
  0\leq\ip{g}{x\star s_{-j}}\leq f(x)
  \qquad (x\in C_j).
\]
Here $x\star s_{-j}$ inserts $x$ in slot $j$. Thus the
linear functional $x\mapsto\ip{g}{x\star s_{-j}}$ lies in
the dual-cone interval $[0,f]$. Extremality forces it to
be a nonnegative multiple of $f$ on all of $V_j$.
Evaluating at $q$ fixes that multiple,
\begin{equation}
 \ip{g}{x\star s_{-j}}=f(x)\ip{g}{q\star s_{-j}} .
 \label{eq:dom}
\end{equation}

If $Q$ had a spectral value $0<t<1$ with nonzero spectral
projection $e$, take $g=te$. Each $q\star s_{-j}$ gives $Q$
value one and hence pairs to zero with $g$. By
Eq.~\eqref{eq:dom}, $g$ would vanish on all products, which
span the root. This contradicts $te\ne0$. Thus $Q$ is a projection.

All the products with $q$ fixed belong to $J_1(Q)$.
Equation~\eqref{eq:dom} extends linearly in $g$ to
$\spn[0,Q]=J_1(Q)$. A vector in this corner orthogonal to $W_j$
therefore pairs to zero with every product. It is zero. This
proves Eq.~\eqref{eq:Wj}. On $W_j$, linearity gives
$\pi_j(w)=u_Z(w)q$. Products formed with a second maximizer
would lie in the same corner and have the same marginal.
The maximizer is unique and therefore pure in the envelope.
\end{argument}

The essential restriction in Eq.~\eqref{eq:dom} is on a
\emph{single} response $g$ of the root. We tested it only on
independent preparations. No product of arbitrary local positive
responses has yet been evaluated on an unknown joint state.

\subsection{Intersecting the faces of certainty}

For a subset $F$ of inputs, choose an extreme response ray at
each $j\in F$ and let $q_j,Q_j,W_j$ be as in
Lemma~\ref{lem:ray}. Such rays exist since the dual cone has a
compact base obtained by fixing evaluation at an interior record.
Here $F$ indexes sites.
\begin{lemma}[Tensor slices]\label{lem:slices}
In the setting of Lemma~\ref{lem:ray}, the space
\begin{align}
 W_F&=\bigcap_{j\in F}W_j=\star(\textstyle\bigotimes_i D_i),
 \label{eq:slice}\\
 D_i&=\begin{cases}\RR q_i&i\in F,\\ V_i&i\notin F\end{cases}
 \nonumber
\end{align}
is a root corner. Its normalized positive base consists of the
states certain to give value one for every $Q_j$, $j\in F$.
\end{lemma}
\begin{argument}
Choose a real basis containing $q_j$ at each fixed input. In
the product basis the intersection just fixes the indicated
indices. The positive face common to the corners is exposed by
$\sum_{j\in F}(\one_Z-Q_j)$ at zero. It is the cone of a
projection corner, without any commutativity assumption on the
$Q_j$. It contains every product with the prescribed $q_j$ and
the remaining entries normalized. These products span $W_F$.
The empty intersection gives the whole root.
\end{argument}

\begin{corollary}[Local cones]\label{cor:rootcorner}
In Lemma~\ref{lem:ray}, each input
cone with its mathematical base is order isomorphic, with
mass preserved, to a root corner and its base. A product of maximizers with all
inputs fixed is a root atom.
\end{corollary}
\begin{argument}
Fix every site except $i$. The insertion
$\ell_i(x)=x\star q_{-i}$ onto the slice and $\pi_i$ restricted
to it are mutual inverses. They are positive by P and E and
preserve mass. This also preserves distinguishable frames and
capacity. For one input the same statement uses the entire root.
Fixing all sites gives a one-dimensional corner and its unique
normalized atom.
\end{argument}

As a check, in the usual product of a qubit and a qutrit,
fixing the qubit to give a rank-one outcome with certainty
leaves a three-dimensional Hilbert subspace. The Hermitian
operators supported there have real dimension nine, precisely
the statistical rank of the qutrit. The argument above obtains
the entire ordered space of the remaining system without
assuming that tensor representation.

This result recovers local \emph{envelopes} even in the absence
of local D and S. It cannot supply missing preparation labels
in a sparse domain. From now on we use the Jordan coordinates
of Proposition~\ref{thm:geometry} at every input. An atom $p_i$,
as a response, generates an extreme ray of the dual cone by
self-duality and has the unique maximizing state $p_i$.
Corollary~\ref{cor:rootcorner} therefore makes every product
of local atoms a root atom.

\subsection{The trace pairing fixes the product of responses}

\begin{theorem}[Positive products]\label{thm:positive}
For a registered composite with L, I, P, E and Jordan cones
with canonical mass at the root and inputs, one has
\begin{align}
 \ip{\prodrec_i x_i}{\prodrec_i y_i}
   &=\prod_i\ip{x_i}{y_i}_i,\label{eq:gram}\\
 T(\textstyle\bigotimes_i f_i)&=\prodrec_i f_i
 \quad\text{in trace coordinates}.\label{eq:product}
\end{align}
These identities hold for all $x_i,y_i,f_i\in J_i$.
In particular $\iota_Z(C_Z)\subseteq C_{\max}$. Products of
complete frames form a complete frame, $r_Z=\prod_i r_i$, and
the lifts are unital Jordan homomorphisms. Any choice of one
lifted element per input is simultaneously diagonalizable.
\end{theorem}
\begin{argument}
Put $p=\prodrec_i p_i$ for local atoms $p_i$. This atom lies
in the corner of every $L_i(p_i)$, so $0\leq p\leq L_i(p_i)$.
Use the \emph{same} $g=p$ in Eq.~\eqref{eq:dom} at successive
inputs, replacing $s_i$ by $p_i$ at each step. We obtain
\begin{equation}
 \ip{p}{\prodrec_i s_i}
 =\Big(\prod_i\ip{p_i}{s_i}_i\Big)\ip{p}{p},
 \qquad \ip{p}{p}=1 .
 \label{eq:iterate}
\end{equation}
Atoms span by spectral resolution. Multilinearity gives
Eq.~\eqref{eq:gram}. By definition $T(\bigotimes_i f_i)$
pairs with a product as $\prod_i\ip{f_i}{s_i}_i$. Equation
\eqref{eq:gram} gives the same value for $\prodrec_i f_i$.
Products span, proving Eq.~\eqref{eq:product}. For positive
$f_i$, P makes the right-hand side positive. Self-duality
therefore gives the maximal-cone inclusion.

Take complete frames $(p_{i,a})_a$. Their product atoms
$p_{\bv}=\prodrec_j p_{j,b_j}$ are orthogonal by
Eq.~\eqref{eq:gram} and sum to $\prodrec_i\one_i=\one_Z$
by Eq.~\eqref{eq:product} and normalization. This proves the
capacity count. In particular
\begin{equation}
 L_i(p_{i,a})=\sum_{\bv:\,b_i=a}p_{\bv}.
 \label{eq:lifts}
\end{equation}
Choose the local frames to diagonalize one arbitrary element
per input. Equation~\eqref{eq:lifts} diagonalizes all the lifts
together. Each lift preserves squares, hence Jordan products by
polarization.
\end{argument}

Conversely, inserting units at all other inputs in the maximal
cone condition gives E by duality. Thus, with the Jordan,
L, I, and P hypotheses held fixed,
\begin{equation}
 \bigl[\pi_i(C_Z)\subseteq C_i\ \forall i\bigr]
 \quad\Longleftrightarrow\quad \iota_Z(C_Z)\subseteq C_{\max}.
 \label{eq:equivalence}
\end{equation}
This equivalence gives a marginal formulation of the usual
positivity requirement. It yields the same class of composites
under the stated hypotheses. The proof recovers the corner
structure before using either product positivity or complex
matrix coordinates.

\subsection{What conditioning preserves}\label{sec:condition}

For $s\in C_Z$, select arbitrary positive responses $b_j$ on all
inputs except $i$. The weighted conditional record $q_i$ is
defined for all $f\in V_i^*$ by
\begin{equation}
 f(q_i)=T(b_1\otimes\cdots\otimes f\otimes\cdots\otimes b_n)(s).
 \label{eq:conditional}
\end{equation}
Theorem~\ref{thm:positive} and the bipolar theorem give $q_i\in C_i$.
It is zero at zero mass. Otherwise $q_i/u_i(q_i)$ is in the
envelope, hence actual by D. For a normalized source and effects
$b_j$ the mass is an outcome probability, since we can complete
the effects to tests. General positive scores can give weights
larger than one. Summing over the outcomes of mathematical tests on the other inputs
recovers $\pi_i(s)$.

In fact for any normalized $w\in C_{\max}$ a pure marginal $p$ at
site $i$ forces $w=p\otimes w_{-i}$, in input order. For other-site
effects the contraction $q_i$ lies between zero and $p$, since the
unit product minus the effect product is a sum of positive products.
Extremality gives $q_i=u_i(q_i)p$. Effects span the dual, yielding
the factorization with the remaining marginal $w_{-i}$ in its
maximal cone \cite{BBLW06,BUW23}. Thus purity of all marginals forces
the independent record. This is a statement about conditional
probabilities and contains no prescription for a measurement
update.

\subsection{Equivalent conditions for composition}\label{sec:equiv}

\begin{theorem}[Composition]\label{thm:equiv}
Assume D and S for the root
and all inputs in the finite-rank setting of Sec.~\ref{sec:records}.
On each registration,
\begin{equation}
 (P_m,C_c,I_j)\quad\Longleftrightarrow\quad
 (\mathrm L,\mathrm I,\mathrm P,\mathrm E).
 \label{eq:pci}
\end{equation}
Neither direction requires coverage.
\end{theorem}
\begin{argument}
Lemmas~\ref{lem:descent} and \ref{lem:products} prove the
forward implication without S.

For the converse, start independently with L, I, P, and E.
By Sec.~\ref{sec:tensors} and D at the root, the normalized
product is actual and realizes the required marginals, proving
\eqref{post:Pm}. Equal joint probabilities give equal images
under $\iota_Z$ because raw local responses span. Injectivity
then gives \eqref{post:Ij}.

For \eqref{post:Cc} use Proposition~\ref{thm:geometry} and
Theorem~\ref{thm:positive}, whose proof used only the linear
conditions and Jordan geometry. Take $s\in K_Z$ and fix raw
events $b_j=e_{a_j|x_j}$ at the other sites in
Eq.~\eqref{eq:conditional}. The single vector $q_i\in C_i$
there represents the entire slice of probabilities at $i$.
If $w=u_i(q_i)>0$, then $s_i=q_i/w$ is actual by D.
If $w=0$, then $q_i=0$ and any $s_i\in K_i$ suffices.
Evaluating at every $e_{a_i|x_i}$ proves the claim.
\end{argument}

The two formulations select the same composites in this
geometry. In particular the extension from conditioning on
raw events to conditioning on arbitrary positive responses
has been proved without requiring the latter as laboratory
tests.

\section{Selecting complex matrices}\label{sec:complex}

We now have two multiplication laws,
one for the number of distinguishable alternatives and one for
the number of independent real parameters. To use both laws we
must know which sectors to count. A direct sum of unrelated
sectors can mask a dimension mismatch.

\subsection{Which sectors belong to the whole?}

\begin{proposition}[Sectors]\label{prop:sectors}
For a registered composite satisfying DSC, the root sectors
correspond bijectively to tuples $\lambda=(\alpha_1,\ldots,\alpha_n)$
of local sectors. Their spans and two counts are
\begin{align}
 W_\lambda&=\star(\textstyle\bigotimes_i V_{i,\alpha_i}),
 \label{eq:sectorW}\\
 r_{Z,\lambda}&=\prod_i r_{X_i,\alpha_i},\qquad
 v_{Z,\lambda}=\prod_i v_{X_i,\alpha_i} .
 \label{eq:counts}
\end{align}
Each restriction inherits the statistical tensor isomorphism
and the cone conditions P and E.
\end{proposition}

The projection $Q_\lambda=T(\bigotimes_i U_{i,\alpha_i})$
tests the specified tuple. Its corner is $W_\lambda$. The point
requiring proof is that this corner cannot split into smaller
sectors. If a further classical label existed, it would have
one definite value on each pure product. Hold all but one
pure input fixed. A change of that label within the remaining
sector would split the local cone by the positive inverse in
Corollary~\ref{cor:rootcorner}. Changing the inputs one at a
time therefore leaves the label constant on a spanning set.
Appendix~\ref{app:sectors} makes this argument precise. These
restrictions are mathematical faces of a single experiment.
No new physical registrations are needed.

\subsection{Comparing dimensions inside one sector}

\begin{proposition}[Field selection]\label{prop:field}
In Proposition~\ref{prop:sectors},
if a tuple contains at least two nonscalar sectors, the
root sector and all its input sectors have complex Hermitian
matrix representations, including order one for scalar sectors.
\end{proposition}
\begin{argument}
Within the tuple write $r_i$ for the local capacities and
$r_\lambda=\prod_i r_i$. Each nonscalar sector has rank at least two.
The simple root sector has rank $r_\lambda\geq4$. By the classification
of simple EJAs \cite{Faraut}, this excludes spin factors of
rank two and the exceptional rank-three algebra. The remaining
possibilities are $\Herm_{r_\lambda}(\mathbb F)$ over
$\mathbb F=\RR,\CC,\HH$.

Fixing all other inputs at atoms realizes input $i$ as a
projection corner in this same algebra by
Corollary~\ref{cor:rootcorner}. It has capacity $r_i$ and
the real dimension of $\Herm_{r_i}(\mathbb F)$. Set
$\kappa=\dim_{\RR}\mathbb F/2$. Counting diagonal and
off-diagonal entries gives
\begin{align}
 v_\kappa(r)&=r[1+\kappa(r-1)],\nonumber\\
 v_\kappa(ab)&-v_\kappa(a)v_\kappa(b)\nonumber\\
 &=ab\kappa(1-\kappa)(a-1)(b-1).
 \label{eq:field}
\end{align}
For real matrices the difference is nonnegative, for quaternionic
matrices nonpositive. Each is strict once two nonscalar ranks
have entered the product. Further factors preserve the strict
inequality, since dimensions are positive and each new difference
has the same weak sign. Both choices contradict
Eq.~\eqref{eq:counts}. Hence $\kappa=1$. The input corners are
complex matrix spaces as well.
\end{argument}

For two capacity-two inputs the real case gives ten parameters
at the root and only nine in the tensor space. The quaternionic
case gives 28 and 36, respectively. The complex case gives 16
in both counts. The force of this count comes
from knowing that the local systems occur as corners of the
same simple root. The argument requires no prior knowledge of the field at
either input.

\subsection{From an anchor to a whole component}\label{sec:propagate}

For the rest of this section call an object \emph{of complex
type} if its ordered space with mass is a direct sum of complex
Hermitian matrix spaces with the ordinary trace. This property
passes through every complete statistical isomorphism. We
first work with DSC alone.

\begin{lemma}[Anchors and flags]\label{lem:anchors}
If at least two independent inputs are nonclassical, all
inputs and the root are of complex type. If just input $j$ is
nonclassical, the root is a finite direct sum of copies of
that input as an ordered space with mass. In the latter case
the root is of complex type if and only if input $j$ is.
\end{lemma}
\begin{argument}
For any tuple with at most one nonscalar sector, all the
remaining cones are rays. The minimal and maximal tensor
cones coincide, since contracting scalar factors reduces their
definitions to the same cone by duality. By P and
Theorem~\ref{thm:positive}, the root sector is therefore a
copy of the single nonscalar sector, or a ray if all are scalar.

Now suppose two or more inputs are nonclassical. Choose
\emph{any} nonscalar sector of one such input and one nonscalar
sector of another. Proposition~\ref{prop:sectors} supplies a
root sector for every completion of this tuple.
Proposition~\ref{prop:field} forces the chosen sectors to be
complex. Repeating the choice exhausts the input sectors.
For each root sector apply the field argument if there are
two or more nonscalar entries and the ray argument otherwise.
This proves the claim for every anchor, including the output.

With just one nonclassical input $j$, let $m_i$ count the
scalar sectors of input $i\ne j$. Each choice of these classical
labels leaves one copy of every sector of $j$. Hence
\begin{equation}
 J_Z\simeq\bigoplus_{\ell=1}^{N}J_j,\qquad
 N=\prod_{i\ne j}m_i\geq1 ,
 \label{eq:repeat}
\end{equation}
with mass the sum of the component masses. The empty product
covers a one-input registration. Uniqueness of the
indecomposable sectors gives the equivalence in both directions.
\end{argument}

The reverse inference in Eq.~\eqref{eq:repeat} is useful when
only the flagged system participates in a nontrivial composite.
It requires no physical procedure for adding or removing a flag.

\begin{corollary}[Coverage]\label{cor:coverage}
Under DSC and R all objects are of complex type.
\end{corollary}
\begin{argument}
From a nonclassical vertex take a shortest finite path to the
set of anchors. If its length is zero, apply
Lemma~\ref{lem:anchors} directly. Otherwise no earlier vertex
is an anchor. A registration with two nonclassical inputs
would make both endpoints of its edge anchors. One with only
classical inputs has a classical root and supplies no edge.
Thus every edge on this path joins a single nonclassical input
to its output. Starting at the anchor, transfer complex type
along each edge by Eq.~\eqref{eq:repeat}, in either direction.
Classical objects are sums of rays.
\end{argument}

\subsection{The reconstruction and its converse}

\begin{theorem}[Reconstruction]\label{thm:main}
Assume the MPE and
$\mathrm{MTL}_0$, finite statistical rank per object, DSC,
and the separate coverage condition R.

\emph{Objects.} For each $X$ there is a mass-preserving real
linear order isomorphism onto a matrix space. For
$\Alg_X=\bigoplus_\alpha M_{d_\alpha}(\CC)$ it satisfies
\begin{align}
 \chi_X &: V_X\longrightarrow(\Alg_X)_{\rm sa},\nonumber\\
 \chi_X(C_X)&=\{\rho\in(\Alg_X)_{\rm sa}:\rho\succeq0\},\nonumber\\
 \chi_X(K_X)&=\{\rho\succeq0:\Tr\rho=1\}\ \text{in }(\Alg_X)_{\rm sa}.
 \label{eq:matrix}
\end{align}
Here $d_\alpha=d_{X,\alpha}\geq1$,
$r_X=\sum_\alpha d_\alpha$, and $v_X=\sum_\alpha d_\alpha^2$.
The response $\eta_X(f)$ is the trace representative of
$(\chi_X^{-1})^* f$, uniquely specified by
\begin{equation}
 f(s)=\Tr[\chi_X(s)\eta_X(f)]\quad(s\in V_X,\ f\in V_X^*).
 \label{eq:born}
\end{equation}
The trace is the sum of ordinary, unnormalized block traces.
This is the Born rule for raw events. Mathematical effects
are precisely positive contractions and mathematical
tests are block-diagonal positive operator-valued measures
(POVMs). Which of them are physically available depends on the
raw catalog.

\emph{Composites.} In each registered composite the block for
$\lambda$ has size $\prod_i d_{i,\alpha_i}$. There exist
coordinates on this block and the corresponding input sectors
in which simple joint responses, single-input marginals, and
independent records are ordinary tensor products of responses,
partial traces, and tensor products of records, respectively.
The state maps preserve order in both directions and
preserve mass. Responses transform by their inverse duals.
The coordinates may depend on $\lambda$ and the registration.

\emph{Converse.} Complete direct sums as above with the stated
tuple representations, consistent raw events and joint catalogs,
and coverage R satisfy DSC and R.
\end{theorem}
\begin{argument}
Corollary~\ref{cor:coverage} gives the ordered matrix spaces.
Proposition~\ref{thm:geometry} identifies the capacities with
the sums of the block sizes. Each block has real dimension
$d_\alpha^2$ and D gives the full base in Eq.~\eqref{eq:matrix}.
Duality gives Eq.~\eqref{eq:born} and the full effect interval.

The remaining issue is to put the individual matrix spaces into
tensor coordinates. In a tuple with two or more nonscalar inputs,
Eq.~\eqref{eq:lifts} gives commuting lifts with one-dimensional
joint eigenspaces for complete local frames. A lifted swap of two
local frame vectors identifies the corresponding eigenspaces while
leaving every other input fixed. In the basis so obtained the
matrix elements of a lifted response depend only on its own two
indices. Appendix~\ref{app:spatial} proves that the resulting
local maps are onto order isomorphisms and yield the claimed
state and response coordinates. With at most one nonscalar input
the minimal and maximal cones coincide, as all other factors are
rays. P and Theorem~\ref{thm:positive} give the result directly.

Conversely, spectral resolutions within the blocks, combined
with their trace weights, give D. Unitary changes of basis take
any ordered orthogonal list of rays in a block to any other of
equal length, giving S. On the real tensor space split into
sector tuples, the stated product representations are linear
bijections on each summand. Agreement with the raw catalogs
then gives L and I. Blockwise positive products and partial
traces, summed over the unused sector labels for a marginal,
give P and E. The reverse implication of
Theorem~\ref{thm:equiv} gives all three clauses of C.
Coverage R is a separate hypothesis of the converse.
\end{argument}

The algebra $\Alg_X$ is a choice of representation. Its ordinary
associative multiplication has an orientation that the statistical
order need not fix. Transposition preserves the Jordan product
and reverses the associative product. Section~\ref{sec:limits}
gives two explicit consequences.

\subsection{How much coverage is needed?}\label{sec:strength}

Two stronger conditions help quantify R. Write $\Rcov$ if
every nonclassical type occurs as an input with a second,
independent nonclassical input. Write $\Rio$ if every
nonclassical type is itself an anchor, allowing output
participation as well.

\begin{figure}[tb]
\centering
\begin{tikzpicture}[x=1cm,y=1cm,font=\footnotesize,
 vertex/.style={circle,draw=inkblue,line width=.7pt,minimum size=6.8mm,inner sep=0pt},
 marked/.style={vertex,fill=deepteal,draw=deepteal,text=white},
 link/.style={draw=inkblue,line width=.8pt}]
\node[inkblue] at (1.70,1.36) {\textbf{Registrations}};
\node at (1.70,.56) {$(A,B)\ \longrightarrow\ Y$};
\node at (1.70,-.56) {$(Y,Q)\ \longrightarrow\ Z$};
\draw[inkblue!35] (3.40,1.54)--(3.40,-1.10);
\node[inkblue] at (5.78,1.36) {\textbf{Nonclassical types}};
\node[vertex] (A) at (4.03,0) {$A$};
\node[marked] (Y) at (5.52,0) {$Y$};
\node[marked] (Q) at (7.29,.69) {$Q$};
\node[marked] (Z) at (7.29,-.69) {$Z$};
\draw[link] (A)--(Y);
\draw[link] (Y)--(Q)--(Z)--(Y);
\end{tikzpicture}
\caption{\label{fig:coverage}Coverage through a classical flag.
Only the second registration has two nonclassical inputs.
Its participants (filled vertices) are anchors. The classical
bit $B$ supplies no vertex. The first registration gives the
edge $A$--$Y$, so the same component includes the unflagged
qubit $A$. Undirected edges record co-occurrence.}
\end{figure}
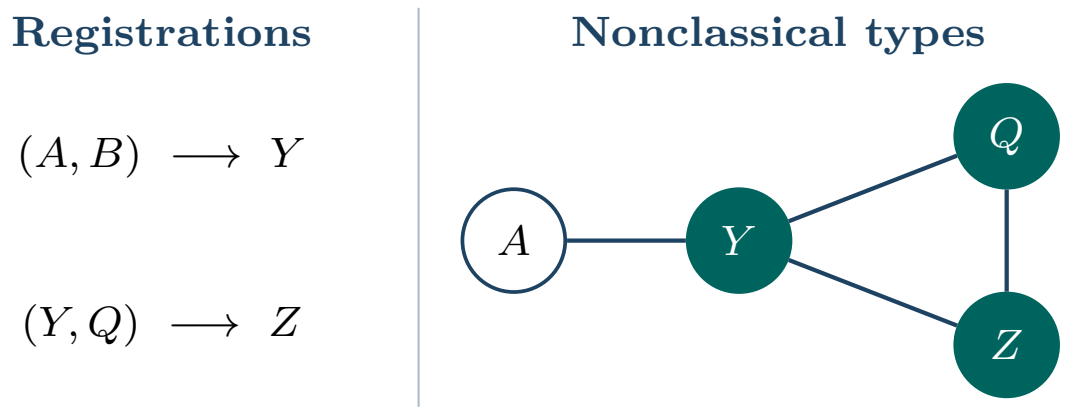

\begin{proposition}[Coverage hierarchy]\label{prop:strict}
Under DSC,
\begin{equation}
 \Rcov\ \Longrightarrow\ \Rio\ \Longrightarrow\ R .
 \label{eq:strict}
\end{equation}
Both converses fail already for finite families.
\end{proposition}
\begin{argument}
The implications follow from the definitions. In both examples
use full complex state spaces with separating raw catalogs,
standard tensor products distributed over direct sums, and
their joint tests. Such models have D and S and satisfy PCI
by the local part of the converse above, independently of R.

First register only the ordinary composite of two independent
qubits. All nonclassical types are anchors. The four-level
root, of statistical rank 16, cannot be identified with either
rank-four input and never occurs as an input. Thus $\Rio$
holds and $\Rcov$ fails.

Next let $A$ be a qubit, $B$ a classical bit, and $Q$ a qutrit.
Register only
\begin{equation}
 (A,B)\longrightarrow Y,\qquad (Y,Q)\longrightarrow Z .
 \label{eq:witnesses}
\end{equation}
The bit gives $Y$ two qubit sectors and $Z$ two sectors of
size six. The statistical ranks of $A,Y,Q,Z$ are $4,8,9,72$,
respectively, so these four vertices are distinct. Only
$Y,Q,Z$ are anchors. The edge from $A$ to $Y$ gives R even
though $A$ is outside the anchor set (Fig.~\ref{fig:coverage}).
Thus $\Rio$ fails.
\end{argument}

Both examples have bounded statistical ranks. Neither
requires the final root to serve as a new input. By contrast,
omitting coverage altogether allows an isolated real two-level
system with full disk of records. Its spectral decompositions
and orthogonal symmetries give D and S, and C has no
registration to constrain. Its indecomposable cone has real
dimension three, impossible for a single complex matrix sector.
R thus has content for the all-object conclusion. An isolated
complex qubit shows that R need not hold in every family
already of complex type.

\subsection{Finite extensions for the converse}\label{sec:reverse}

Start with a finite target family of standard realizations.
Choose full state spaces and separating catalogs containing
the specified events. Additional tests must respect every fixed
statistical quotient, event identity, and calibration. For each
nonclassical component without an anchor, choose one representative.
Register a fresh independent instance of its type, with a
declared complete statistical isomorphism, in a standard
composite with an independent complex qubit. Use the full
tensor direct sum and a compatible catalog at the root.

The chosen type, the auxiliary qubit, and the new output are
all anchors of this same registration. Thus one addition per
uncovered component suffices. The finite target needs only
finitely many additions. There is no such finiteness claim
for an arbitrary infinite initial family. The qubit is a
convenience in this construction. Field selection required
no prescribed reference system. If a task forbids compatible
extensions, comparisons must use the correspondingly
restricted class on both sides.

\section{Correlations, steering, and entanglement}\label{sec:tasks}

Throughout this section we assume the hypotheses of
Theorem~\ref{thm:main}, including coverage R.
The matrix description of each sector tuple still allows the
coordinates at one input to depend on the sectors of the other
inputs. In a Bell experiment a laboratory must use one measurement
for each setting, with no knowledge of which settings others
choose. An entanglement test must retain the physical partition
even when it uses measurements on the whole. We first give a
single representation that meets both requirements. We then
adapt its construction to keep a trusted system fixed.

\subsection{A representation for the entire experiment}

Fix one registration~\eqref{eq:register}. Let
$\Hil_{i,\lambda}=\CC^{d_{i,\alpha_i}}$ and
$\Hil_\lambda=\bigotimes_i\Hil_{i,\lambda}$. Assemble the
adapted root coordinates of Theorem~\ref{thm:main} as
$\chi_Z^{\rm ad}(s)=\bigoplus_\lambda R_\lambda(s)$. A local
response $f_i$ has a matrix $F_i^{(\lambda)}$ on the appropriate
sector in the coordinates for $\lambda$. Then
\begin{equation}
 T(\textstyle\bigotimes_i f_i)(s)=
 \sum_\lambda\Tr\!\left[R_\lambda(s)\bigotimes_i F_i^{(\lambda)}\right].
 \label{eq:tuple}
\end{equation}
For a normalized record, the blocks are positive and their
traces sum to one. The labels $\lambda$ carry probabilities
before any setting is chosen. Let $\chi_{i,\lambda}$ denote
the adapted state coordinates on $V_{i,\alpha_i}$.
The full local marginal in the original statistical space is
\[
 \pi_i(s)=\sum_\lambda\chi_{i,\lambda}^{-1}
       \bigl(\Tr_{-i} R_\lambda(s)\bigr),
\]
where each term is included in its sector of $V_i$ and
$\Tr_{-i}$ traces out the other factors in that tuple.
Thus the partial traces are combined only after undoing the
possibly different local coordinate choices.

\begin{figure}[!t]
\centering
\begin{tikzpicture}[x=.68cm,y=.68cm,font=\footnotesize]
\node[inkblue] at (2,5.18) {Label at laboratory $B$};
\node[inkblue,rotate=90] at (-1.28,2) {Label at laboratory $A$};
\foreach \r/\name in {0/11,1/12,2/21,3/22}{
 \node at (\r+.5,4.45) {$\name$};
 \node at (-.49,3.5-\r) {$\name$};
 \foreach \c in {0,1,2,3}{
 \ifnum\r=\c
  \fill[deepteal!82] (\c,3-\r) rectangle ++(1,1);
  \node[white] at (\c+.5,3.5-\r) {$R_{\name}$};
 \else
  \fill[inkblue!7] (\c,3-\r) rectangle ++(1,1);
 \fi}
}
\foreach \k in {1,2,3}{
 \draw[white,line width=.8pt] (\k,0)--(\k,4);
 \draw[white,line width=.8pt] (0,\k)--(4,\k);
}
\draw[inkblue!42] (0,0) rectangle (4,4);
\draw[flow] (1.05,3.5)--(5,3.5);
\node[anchor=west,align=left] at (5.05,3.5)
 {Matching labels\\retain the four\\source blocks.};
\draw[flow] (3.5,1.5)--(5,1.5);
\node[anchor=west,align=left] at (5.05,1.5)
 {The left inverse\\assigns unused\\weight to $\omega$.};
\end{tikzpicture}
\caption{\label{fig:flags}Two laboratories with two sectors each.
Both store the same pair $\lambda=(\alpha,\beta)$, written
$\alpha\beta$. Each cell represents a tensor subspace, irrespective
of its dimension. Only the teal diagonal cells carry weight in
$\Phi(s)$. The pale cells allow different extensions of the
same response away from the image.}
\end{figure}
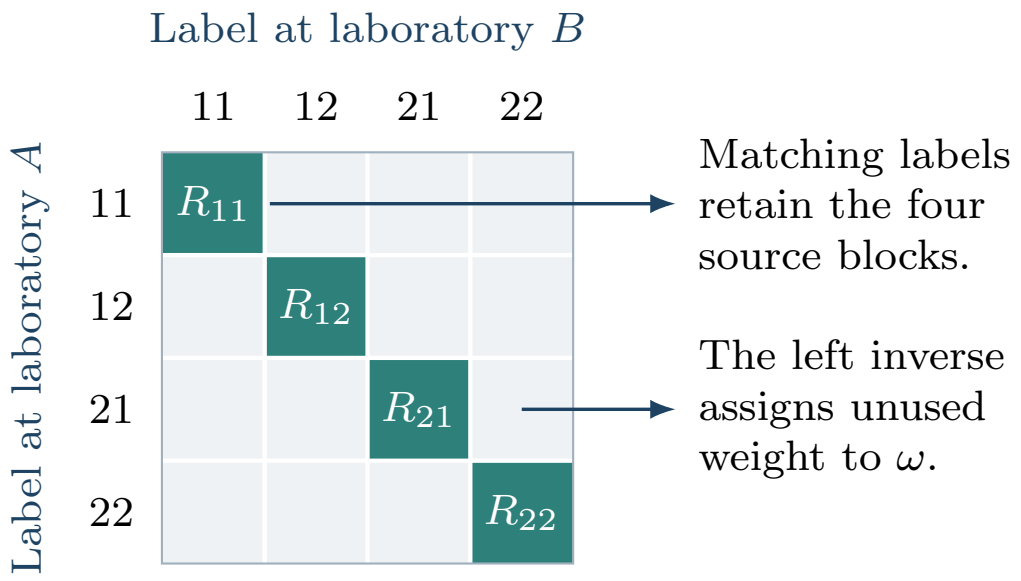

\begin{theorem}[One embedding]\label{thm:flags}
For each registration
there is a real linear order embedding $\Phi$ of $V_Z$ into the
Hermitian operators on a finite tensor product $\Hil'$.
It has a positive left inverse $\rec$. Both maps preserve
mass. Every mathematical root response has a fixed representation by the unital positive map
$\Gamma=\rec^*$ in trace coordinates. Local tests have local
POVM representations. Both descriptions of a joint response
give the same pairing on the image of every record. The maps
can be fixed independently of the records and tests to be used.
\end{theorem}
\begin{argument}
Give each laboratory a direct-sum label for the \emph{entire}
tuple, with $\Hil'_i=\bigoplus_\lambda\Hil_{i,\lambda}$ and
$\Hil'=\bigotimes_i\Hil'_i$. Denote the summand inclusions by
$V_{i,\lambda}$ and put $V_\lambda=\bigotimes_i V_{i,\lambda}$.
The projection onto the subspace with matching labels is
$\Pi=\sum_\lambda V_\lambda V_\lambda^\dagger$. Set
\begin{align}
 \Phi(s)&=\sum_\lambda V_\lambda R_\lambda(s)V_\lambda^\dagger,
 &F'_i&=\bigoplus_\lambda F_i^{(\lambda)} .
 \label{eq:flags}
\end{align}
The operators for each local test sum to the identity and are
positive. By block compression, Eq.~\eqref{eq:tuple} equals
$\Tr[\Phi(s)\bigotimes_i F'_i]$. All settings act on the
same spaces.

Choose one normalized independent root record $\omega$.
On every Hermitian $Y$ define
\begin{align}
 \chi_Z^{\rm ad}(\rec Y)
 &=\bigoplus_\lambda V_\lambda^\dagger YV_\lambda
 \nonumber\\[-2pt]
 &\quad+\Tr[(I-\Pi)Y]\,\chi_Z^{\rm ad}(\omega).
 \label{eq:return}
\end{align}
For $Y\succeq0$ both terms are positive. Their traces sum to
$\Tr Y$. Matching blocks are recovered unchanged from $\Phi(s)$
and the second term vanishes there. Thus $\rec\Phi=\id_{V_Z}$,
so $\Phi$ also reflects positivity. For a root response $G$
represented by blocks $G_\lambda$ the dual formula is
\begin{equation}
 \Gamma(G)=\sum_\lambda V_\lambda G_\lambda V_\lambda^\dagger
                 +G(\omega)(I-\Pi).
 \label{eq:gamma}
\end{equation}
It gives $\Tr[\Phi(s)\Gamma(G)]=G(s)$ simultaneously for all
responses and takes root tests to POVMs.
\end{argument}

For a product response $G$, the operators $\Gamma(G)$ and
$\bigotimes_i F'_i$ agree after compression to the matching
subspace. They may differ elsewhere (Fig.~\ref{fig:flags}).
Use the local tensor realization for the registered joint
tests and $\Gamma$ for other root tests. The original statistical
identities hold on all represented records. The enlarged space
need not be filled, and an independent record may acquire
classically correlated labels. Positivity of the left inverse
is a mathematical property. We assert no physical channel.

\subsection{Exact joint probabilities}\label{sec:bell}

For the following comparisons, fix the task labels and indicated
partition. Allow arbitrary finite dimensions on free inputs and
the compatible additions described in Sec.~\ref{sec:reverse}.
An extra bound on dimension or an identity between preparations
in several tasks changes the model class. We use the subscript
$\ips$ for data from these finite-rank DSC models with R.
The reverse inclusions compare model classes. They need not
hold in a single fixed laboratory catalog.

\begin{theorem}[Bell behaviors]\label{thm:bell}
For each finite Bell scenario $\Sigma$ with nonempty local
setting and outcome sets,
\begin{equation}
 \mathcal B_{\ips}(\Sigma)=\Qfin(\Sigma),
 \label{eq:bellset}
\end{equation}
where the right side is the set of exact spatial quantum
behaviors with arbitrary finite local dimensions.
\end{theorem}
\begin{argument}
Apply Eq.~\eqref{eq:flags} to the target raw outcomes. One
density matrix $\rho=\Phi(s)$ works for every setting tuple,
\begin{equation}
 p(\av|\xx)=\Tr\!\left[\rho\bigotimes_i E^{(i)}_{a_i|x_i}\right].
 \label{eq:bell}
\end{equation}
Conversely, start with any such state and local POVMs. Include the
specified tests in separating catalogs on full matrix state
spaces, take their standard joint tests, and extend coverage
as above. The converse in Theorem~\ref{thm:main} gives a model
with the same probabilities.
\end{argument}
The union over finite dimensions involves no closure. We do
not pass to the commuting-operator model. Closure can change
the spatial set \cite{Slofstra}.

\subsection{One fully calibrated trusted block}\label{sec:steering}

Now fix $(A_1,\ldots,A_k,B)\to Z$ with $k\geq0$ free
laboratories and one trusted block. Its entire mass-preserving
order isomorphism
\begin{equation}
 \chi_B: V_B\longrightarrow
          \bigoplus_\beta\Herm_{d_\beta}(\CC)
 \label{eq:cal}
\end{equation}
is prescribed, with the response coordinates fixed by its
inverse dual. This includes the dimension of $B$. Leave the
trusted argument in Eq.~\eqref{eq:conditional} open and define
\begin{equation}
 f(\tau_{\av|\xx})=
 T\!\left(\bigotimes_{i=1}^k e^{(i)}_{a_i|x_i}\otimes f\right)(s)
 \quad (f\in V_B^*).
 \label{eq:tau}
\end{equation}
These positive weighted records sum to $\pi_B(s)$ for each
$\xx$. A zero-probability branch is the zero record.

\begin{theorem}[Steering]\label{thm:steering}
For fixed free-party grouping and finite target settings and
outcomes, the families $\{\chi_B(\tau_{\av|\xx})\}$ are exactly
the finite-dimensional quantum assemblages with that trusted
calibration, block diagonal for a direct sum. Only the free sites may be
enlarged. Membership in the local hidden state (LHS) model
is preserved in both directions for the same hidden response
domain and mixture convention.
\end{theorem}

The key freedom is to transpose an \emph{entire} tuple, including
all free effects, when a trusted sector has the opposite
orientation. Only the free sites then receive the full label
$\lambda$. Writing $R_\lambda$ and the local effects in these adjusted
coordinates, we obtain
\begin{align}
 \sigma_{\av|\xx}&=\bigoplus_\beta
   \sum_{\lambda:\beta(\lambda)=\beta}
    \Tr_{A_1\cdots A_k}\!\left[
       (E_{\av|\xx}^{(\lambda)}\otimes I_\beta)R_\lambda\right],
 \label{eq:assemblage}\\
 E_{\av|\xx}^{(\lambda)}&=\bigotimes_{i=1}^k
                 E^{(i,\lambda)}_{a_i|x_i} .\nonumber
\end{align}
Appendix~\ref{app:trusted} proves the calibration step, both
inclusions, and the LHS assertion. Positivity and a common sum
alone are not used to infer a quantum realization for several
free parties. Incomplete trusted readout may reveal only a
projection of the assemblage \cite{WJD07,Steer}.

\subsection{The whole state and its physical partition}\label{sec:ent}

Fix a direct partition $\pi=(B_1,\ldots,B_m)$ with $m\geq1$,
each block an independent input of this registration. Define
\begin{equation}
 \Sep_{\ips,\pi}=\conv\{\prodrec_j s_j:s_j\in K_{B_j}\}.
 \label{eq:seprecord}
\end{equation}
This question uses the full source record. It depends on which
factors are specified \cite{Werner,Horodecki}.

\begin{theorem}[Full separability]\label{thm:sep}
For every $s\in K_Z$, the same $\Phi$ as in
Theorem~\ref{thm:flags} preserves all root statistics and satisfies
\begin{equation}
 s\in\Sep_{\ips,\pi}\quad\Longleftrightarrow\quad
 \Phi(s)\in\Sep_{\mathrm Q,\pi},
 \label{eq:sep}
\end{equation}
where the quantum set uses the corresponding $m$ enlarged
factors. Conversely every finite-dimensional quantum state with
its specified partition and classification has a realization
in the free model class.
\end{theorem}
\begin{argument}
Let $\Sep_\lambda^+$ be the cone generated by positive matrix
products for the tuple. Multilinearity gives
\begin{equation}
 \chi_Z^{\rm ad}(\cone\Sep_{\ips,\pi})
            =\bigoplus_\lambda\Sep_\lambda^+ .
 \label{eq:sepcone}
\end{equation}
Indeed, expand each local record into sectors. Conversely any
one-tuple positive product can be pulled back in its adapted
coordinates and extended by zero at the other sectors. P gives
the product and D gives actual normalized factors.

Each $V_\lambda$ is a product of local isometries, so $\Phi$
preserves separability. Crucially, the compression in every
summand of Eq.~\eqref{eq:return} is local too. It sends every
positive product to a positive product or zero. The residual
weight is nonnegative on positive inputs and multiplies the
fixed separable $\omega$. Thus $\rec$ preserves the separable
cone. Applying it to $\Phi(s)$ proves the reverse implication.
For the model-class converse, use full standard matrix models
and the coverage extension. Their independent-record convex
hull is the ordinary separable set.
\end{argument}

Entanglement here means failure of full
separability. For three or more factors this includes states
that are separable across some bipartition. Genuine multipartite
entanglement is a stricter property.

As a corollary, the possible pairs $(P,\ell)$ of a target table
and the actual source label $\ell\in\{\mathrm{sep},\mathrm{ent}\}$
are the same in the two free model classes. The label need not
be a function of $P$. With at least two blocks one can append
an entangled pair to any quantum realization and ignore it in
the readouts. Tracing out the original systems leaves that pair,
so the enlarged source is entangled. Conversely the separable
image is the convex hull of independent block behaviors. For
free Bell laboratories this is the local polytope, since
shared finite classical labels realize its mixtures.

\subsection{One source, three questions}\label{sec:source}

Take $|\Phi^+\rangle=(|00\rangle+|11\rangle)/\sqrt2$ and let
both laboratories choose $S_1=\sigma_x$ or $S_2=\sigma_z$.
Write $P_{a|x}=(I+aS_x)/2$, $a=\pm1$. The identity
$\langle\Phi^+|A\otimes B|\Phi^+\rangle=\Tr(A^{\Tt}B)/2$
gives
\begin{equation}
 p(a,b|x,y)=\tfrac14(1+ab\,\delta_{xy}).
 \label{eq:twosigns}
\end{equation}
Two independent fair signs shared in advance, one per setting,
reproduce this entire table.

With the second qubit calibrated, the weighted conditional states are
$P_{a|x}/2$, since these projectors are real. A nonzero positive hidden
contribution to any one of them must have support on that
projector's ray. Each hidden state must contribute to some
outcome at each setting, but an $x$ ray and a $z$ ray intersect
only at zero. This excludes an LHS decomposition, including
general mixtures by refining to the four deterministic sign
choices. Finally the pure source has marginal $I/2$. A pure
separable state is a product by extremality and would have pure
marginals. The source is entangled. The three answers depend on how much information about
this one preparation the task retains.

\section{Universality of the static reconstruction}\label{sec:statics}

Given two preparations, we can vary a test to distinguish
them. Given a list of outcomes, we can vary the preparation
to predict them. Both optimizations use the same pairing.
The order isomorphism of Theorem~\ref{thm:main} transports
an entire class of such problems. Table~\ref{tab:tasks}
lists seven illustrations using established quantum results.

\begin{table*}[t]
\caption{\label{tab:tasks}What is held fixed in each static task.
All tests in the optimization are mathematical. The last column points
to the result for the specified domain. Product additivity additionally
uses a registered composite.}
\begin{ruledtabular}
\begin{tabular}{@{}llll@{}}
Question & Given data & Variable or constraint & Result \\ \hline
Prediction & Selected outcomes and weights & One preparation & Largest eigenvalue, Eq.~\eqref{eq:fgur}\\
Discrimination & Two states and a prior & Binary test & Trace norm, Eq.~\eqref{eq:helstrom}\\
Overlap & Two states & Common finite test & Root fidelity, Eq.~\eqref{eq:fidelity}\\
Entropy & One state & Fine-grained test & Majorization, Eq.~\eqref{eq:major}\\
Joint test & Two tests & Both marginal tests prescribed & Positive matrices, Eq.~\eqref{eq:joint}\\
Maximum entropy & Score and mean & State with that mean & Gibbs law and limits, Appendix~\ref{app:gibbs}\\
Pentagon & One object and an exclusivity cycle & State and five sharp events & Sector threshold, Eq.~\eqref{eq:pentagon}
\end{tabular}
\end{ruledtabular}
\end{table*}

\subsection{Transport of intrinsic tasks}

\begin{corollary}[Static tasks]\label{cor:transport}
Fix an object $X$ with its full records and mathematical tests
as in
Theorem~\ref{thm:main}. Let a task have finitely many variables.
These may be records, mathematical responses or tests, or
other objects intrinsic to the ordered space
$(V_X,C_X,C_X^*,u_X)$. Suppose the data are transported with
the variables and all predicates, constraints, and real objective
values are invariant under mass-preserving order isomorphisms
and their inverse duals. Then the task on $X$ and the task on
its matrix direct sum have bijective feasible sets and equal
sets of objective values.
\end{corollary}
\begin{argument}
Apply $\chi_X$ to the records and $\eta_X$ to the responses.
Equation~\eqref{eq:born} preserves every pairing. Both cones,
the unit, affine combinations, and test sums are carried in both
directions. Linear bijections preserving the cones preserve their
extreme rays, and affine bijections of the bases and effect
intervals preserve their extreme points. Thus purity, sharpness,
fine graining, frames, and their complete spectral coefficients
are preserved. Applying these maps componentwise gives a
bijection $\Xi$ with
\begin{equation}
 \Xi(\mathcal F_{\ips})=\mathcal F_{\mathrm Q},\qquad
 g_{\mathrm Q}\circ\Xi=g_{\ips}
 \quad\text{on }\mathcal F_{\ips},
 \label{eq:transport}
\end{equation}
where $\mathcal F$ denotes feasibility and $g$ the objective.
The invariance hypothesis gives the second equality and preserves
any further intrinsic constraints.
\end{argument}

This includes simultaneous infeasibility, equality of suprema
and infima on nonempty domains even in the extended reals,
and correspondence of optimizers when attained. For a fixed
object the comparison space is its own matrix direct sum.
For instance, if the unused subspace in Eq.~\eqref{eq:gamma}
is nonzero, a sharp $G$ with $0<G(\omega)<1$ acquires an
intermediate eigenvalue there. Thus the embedding of
Theorem~\ref{thm:flags} need not preserve sharpness.
An objective involving a prescribed external orientation or a
particular laboratory implementation needs its own justification.
For free finite-dimensional realizations the reverse models of
Sec.~\ref{sec:reverse} supply the other inclusion.

\subsection{Predicting selected outcomes}\label{sec:fgur}

For finitely many effects $e_j$ and weights $w_j\geq0$ summing
to one, maximize the average prediction score \cite{OW10}.
Writing $E_{j,\alpha}$ for the block matrices of $e_j$ gives
\begin{align}
 \zeta&=\max_{s\in K_X}\sum_j w_j e_j(s)\nonumber\\
 &=\max_\alpha\lambda_{\max}
           \left(\sum_j w_j E_{j,\alpha}\right).
 \label{eq:fgur}
\end{align}
This is the fine-grained uncertainty bound. To see it, expand
the score as $G=\sum_k g_k p_k$ in a Jordan
frame. Then $\ip{G}{s}$ averages $g_k$ with nonnegative
weights $\ip{p_k}{s}$ summing to one. The largest coefficient
is attained on its atom, which is actual by D. Only the last
matrix expression requires complex coordinates.

For a qubit and sharp binary tests along unit Bloch directions
$\mathbf n_j$ with selected signs $\epsilon_j=\pm1$ this gives
\begin{equation}
 \zeta=\tfrac12\left(1+
        \left\|\textstyle\sum_j w_j\epsilon_j\mathbf n_j\right\|_2
                 \right).
 \label{eq:bloch}
\end{equation}
The equal-weight $x,z$ test has optimum
$(1+1/\sqrt2)/2$ along the signed bisector. A classical simplex
instead gives the largest score on a vertex.

\subsection{Deciding between two preparations}\label{sec:discrimination}

Fix $s,t\in K_X$ and write $\rho=\chi_X(s)$ and
$\sigma=\chi_X(t)$. A binary mathematical decision is represented by an effect $e$,
where its first outcome declares $s$. With prior $\eta\in[0,1]$,
the two natural optimizations yield \cite{H76}
\begin{align}
 d(s,t)&=\max_{0\leq e\leq u_X}|e(s)-e(t)|
          =\tfrac12\|\rho-\sigma\|_1,\nonumber\\
 P_{\rm succ}&=\max_{0\leq e\leq u_X}
   [\eta e(s)+(1-\eta)(1-e(t))]\nonumber\\
 &=\tfrac12(1+\|\eta\rho-(1-\eta)\sigma\|_1).
 \label{eq:helstrom}
\end{align}
The maximizing effect can be sharp. This result gives total
variation distance and Bayes success probability for classical
records. Appendix~\ref{app:dist} derives the formulas.

\subsection{The least probability overlap}\label{sec:fidelity}

A different way to compare the records is to ask how far a
test can reduce the classical overlap of their distributions.
The Fuchs--Caves expression \cite{FC95} is
\begin{align}
 b(s,t)&=\inf_{(e_a)\in\MM_X}\sum_a\sqrt{e_a(s)e_a(t)}
 \nonumber\\
 &=\Tr\sqrt{\sqrt\rho\,\sigma\sqrt\rho}
   =\|\sqrt\rho\sqrt\sigma\|_1 .
 \label{eq:fidelity}
\end{align}
This is root fidelity. Squared fidelity is $F_{\rm fid}=b^2$,
and the Bures distance function is $\sqrt{2-2b}$. The infimum
is attained by a complete rank-one frame test, including for
singular states. The states need not share a spectral frame.
Appendix~\ref{app:fidelity} proves attainment without assuming
purification. For $|0\rangle$ and $|+\rangle$ we get
$b=1/\sqrt2$ and equal-prior success $(1+1/\sqrt2)/2$.

\subsection{Spectra, measurement entropy, and products}\label{sec:entropy}

Complete a frame decomposition of $s$ with zero coefficients,
and denote its unique spectrum by $\lambda(s)$. With a fixed
logarithm base greater than one and $0\log0=0$, set
\begin{equation}
 \hsp(s)=\hsh(\lambda(s))=-\Tr(\rho\log\rho),
 \label{eq:entropy}
\end{equation}
where $\hsh$ is Shannon entropy. For blocks $q_\alpha\rho_\alpha$
of trace $q_\alpha$ this equals
$\hsh(q)+\sum_\alpha q_\alpha\hsp(\rho_\alpha)$, omitting
zero-weight terms.

What does a test see of this intrinsic spectrum? Every
fine-grained mathematical test with probabilities $z_a=e_a(s)$
obeys the majorization and minimum-entropy relations
\cite{BBKM15}
\begin{align}
 \lambda(s)&\succ z,\nonumber\\
 \hsp(s)&=\min_{(e_a)\in\MM_X^{\rm fine}}\hsh(z).
 \label{eq:major}
\end{align}
To prove this, remove zero outcomes. In trace coordinates
$e_a=c_a p_a$ with $p_a$ an atom and $0<c_a\leq1$.
For a complete spectral frame $s=\sum_k\lambda_k q_k$ put
$D_{ak}=\ip{e_a}{q_k}$. This nonnegative matrix has column sums
one and row sums $c_a\leq1$. It can be rectangular. Pad the
sorted spectrum by zeros, setting $\lambda_k^\downarrow=0$
for $k>r_X$. For any $m$ outcomes in a set $A$, $t_k=\sum_{a\in A}D_{ak}$ obeys
$0\leq t_k\leq1$ and $\sum_k t_k\leq m$. Hence
\begin{equation}
 \sum_{a\in A}z_a=\sum_k t_k\lambda_k
      \leq\sum_{k=1}^m\lambda_k^\downarrow .
 \label{eq:budget}
\end{equation}
Sort and pad both vectors with zeros to equal length. Taking
the largest $m$ outcomes proves majorization, since both totals
are one. Concavity of $-x\log x$, with any missing row weight
placed on zero, also gives the entropy inequality directly.
The spectral test attains equality. The same minimum principle
holds for any Schur-concave entropy invariant under zero padding.
If arbitrary coarse grainings were allowed, the one-outcome test
would give zero on every record.

For any registered direct composite one further result follows
from the product frames of Theorem~\ref{thm:positive},
\begin{equation}
 \hsp(\prodrec_i s_i)=\sum_i \hsp(s_i).
 \label{eq:additivity}
\end{equation}
Indeed, multiply the spectral resolutions of the $s_i$. The
products of their coefficients are the complete root spectrum,
and Shannon entropy adds on product distributions. This argument
uses neither a common choice of orientation nor the enlarged
representation. It applies to independent records.

\subsection{When do two tests have a common refinement?}\label{sec:joint}

On a single object two tests $(e_a),(f_b)$ are jointly measurable if a
mathematical test $(g_{ab})$ has them as its marginals. This differs from C,
which concerns separate physical instances. The inverse-dual
bijection in Eq.~\eqref{eq:born} gives the exact feasibility test
in each block,
\begin{equation}
 G_{ab}\succeq0,\quad\sum_bG_{ab}=E_a,\quad\sum_aG_{ab}=F_b .
 \label{eq:joint}
\end{equation}
Normalization follows by summing. For two sharp mathematical tests (every effect is sharp), this
is equivalent to pairwise commutation across their two families
of projections. For unbiased binary qubit tests
$E_x=(I+x\mathbf a\cdot\boldsymbol\sigma)/2$ and
$F_y=(I+y\mathbf b\cdot\boldsymbol\sigma)/2$, with
$x,y=\pm1$ and Bloch lengths at most one, the exact condition
is \cite{BH08}
\begin{equation}
 \|\mathbf a+\mathbf b\|_2+\|\mathbf a-\mathbf b\|_2\leq2 .
 \label{eq:jointbit}
\end{equation}
Thus orthogonal axes with a common sharpness admit a joint
test precisely through $1/\sqrt2$. Appendix~\ref{app:joint}
derives both criteria. Existence in $\MM_X$ does not guarantee
registration of the joint apparatus.

\subsection{Maximum entropy with a prescribed score}\label{sec:gibbs}

Fix a real response $h$ and let $H=\eta_X(h)$. The score can
be signed and is supplied by the task. For natural logarithms
and finite $\beta\in\RR$, the Gibbs variational principle
\cite{J57} becomes
\begin{align}
 \max_{s\in K_X}\{\hsp(s)-\beta h(s)\}
   &=\log Z_\beta,\qquad Z_\beta=\Tr e^{-\beta H},\nonumber\\
 \chi_X(s_\beta)&=e^{-\beta H}/Z_\beta .
 \label{eq:gibbs}
\end{align}
The maximizer is unique. At a fixed mean strictly between the
extreme eigenvalues of a nonconstant $H$, a unique multiplier
produces that mean. At either endpoint the optimum is uniform
on the corresponding eigenspace. Appendix~\ref{app:gibbs}
also treats the constant and infeasible cases. Nothing here
identifies $H$ as a generator of time translations or $\beta$
as a physical inverse temperature.

\subsection{A sharp pentagon of exclusive events}\label{sec:kcbs}

Choose five sharp effects on $X$, indexed cyclically, with
$(e_i,e_{i+1},u_X-e_i-e_{i+1})\in\MM_X$. The same $e_i$
appears in both neighboring contexts. Projections
$P_i=\eta_X(e_i)$ then satisfy $P_iP_{i+1}=0$. The score
$S_5=\sum_{i=0}^4 e_i(s)$ is the probability form of the
Klyachko--Can--Binicio\u{g}lu--Shumovsky (KCBS) test
\cite{KCBS08,CSW14}. A deterministic noncontextual assignment
chooses exactly one outcome per context and gives shared events
the same value. At most two nonadjacent vertices can be chosen,
so every mixture of such assignments has $S_5\leq2$. Two
nonadjacent choices attain the bound on the abstract cycle.

On a fixed object, optimize over all actual states and all such
mathematical events, allowing zero, repeated, and higher-rank
projections. The exact classification is
\begin{equation}
 S_{5,\max}(X)=
 \begin{cases}
  2 & \max_\alpha d_\alpha\leq2,\\
  \sqrt5 & \max_\alpha d_\alpha\geq3 .
 \end{cases}
 \label{eq:pentagon}
\end{equation}
The Gram bound, the attaining qutrit construction, and the
two-dimensional obstruction are proved in
Appendix~\ref{app:pentagon}. The qutrit construction with the finite extension of
Sec.~\ref{sec:reverse} gives the free model-class maximum $\sqrt5$. Two qubit sectors have total capacity four
yet achieve only two, whereas one qutrit sector of capacity
three reaches $\sqrt5$. It is the size of a single sector that
matters here.

With the five effects held fixed, only the state optimization
remains, giving $\max_\alpha\lambda_{\max}(\sum_i P_{i,\alpha})$
by Eq.~\eqref{eq:fgur} after rescaling. Requiring five distinct
nonzero events would also change the feasible set. Without sharpness, summing the five
inequalities $e_i+e_{i+1}\leq u_X$ gives
$2\sum_i e_i\leq5u_X$, hence $S_5\leq5/2$.
The choice $e_i=u_X/2$ at every vertex attains this bound on
any object. Sharpness is therefore essential to the quantum
pentagon bound stated above.
An experiment needs the corresponding registered tests and
consistent event identities. The classical bound here concerns
the specified deterministic assignments and their mixtures.

\section{Relation to other reconstructions and scope}\label{sec:compare}

Three distinctions locate the result. Which probabilities
specify a composite? When do all positive local responses
have a positive product? Which registrations are needed to
select complex matrices for a family? Table~\ref{tab:compare}
compares the hypotheses used at these steps. The equivalence
in Eq.~\eqref{eq:pci} concerns a fixed registration, whereas
the strict implications in Eq.~\eqref{eq:strict} concern a
family of registrations. Neither result orders entire
reconstruction programs by logical strength.

\begin{table*}[t]
\caption{\label{tab:compare}Selected hypotheses at the composition step.
Local tomography means separation of joint states by local product
statistics. An entry referring to a derived structure describes what
is available at that step. Earlier postulates may differ substantially.
The table compares the indicated results, without ordering whole
theories by strength.}
\newcommand{\tcell}[2]{\parbox[t]{#1\textwidth}{\raggedright #2\strut}}
\begin{ruledtabular}
\begin{tabular}{@{}lll@{}}
\tcell{.208}{Approach}&\tcell{.394}{Composition and available systems}
 &\tcell{.343}{Role of the result}\\ \hline
\tcell{.208}{Barnum and Wilce \cite{BW14}}
 &\tcell{.394}{Factorizably homogeneous self-dual models, locally
 tomographic composites for pairs, and a qubit}
 &\tcell{.343}{Complex quantum models with possible superselection
 sectors (Proposition 1)}\\[4pt]
\tcell{.208}{Barnum, Graydon, and Wilce \cite{BGW20}}
 &\tcell{.394}{Jordan composites with product conditions,
 compatible local dynamics, and generation by products}
 &\tcell{.343}{For simple special inputs the composite is an ideal
 of the universal tensor product (Theorem~4.15)}\\[4pt]
\tcell{.208}{Niestegge \cite{Niestegge20LT}}
 &\tcell{.394}{A locally tomographic self-composite of propositions
 with orthogonality and additivity conditions}
 &\tcell{.343}{Complex matrix blocks in the absence of spin factors.
 Spin factors can also occur (Theorems 7.3 and 7.4)}\\[4pt]
\tcell{.208}{Barnum, Ududec, and van de Wetering \cite{BUW23}}
 &\tcell{.394}{State and effect products, local tomography, and
 self-composition in the homogeneous, continuously pure-transitive
 setting}
 &\tcell{.343}{Simple complex quantum systems by comparing rank
 and dimension (Theorem~54)}\\[4pt]
\tcell{.208}{Arai, Ono, and Umekawa~\cite{AOU26}}
 &\tcell{.394}{Products of states and effects, local tomography,
 and entropy requirements on the self-composite}
 &\tcell{.343}{A direct-sum characterization of the local system
 from the composite (Theorem 6)}\\[4pt]
\tcell{.208}{Ono and Umekawa \cite{OU26}}
 &\tcell{.394}{Operational composition, local tomography, and
 retrodiction. Symmetric cones and product bounds at the matrix step}
 &\tcell{.343}{Coherent orientations and an operational theory
 including channels and recovery maps (Sec.~S5)}\\[4pt]
\tcell{.208}{Present work}
 &\tcell{.394}{Coexisting marginals, valid conditional records, and joint
 identification on each registration. Separately, an anchor
 in each nonclassical component}
 &\tcell{.343}{Independent products and positive product responses
 follow. Classical extensions transmit complex type. Tensor
 coordinates are adapted to each sector tuple}
\end{tabular}
\end{ruledtabular}
\end{table*}

\subsection{Which products are assumed?}

In the usual finite-dimensional probabilistic framework, states
and effects are paired ordered spaces \cite{Barrett07,Plavala23}.
Here the linear spaces come from probabilities on a full catalog.
The cost of passing from an arbitrary set of preparations to the
entire closed base is explicit in D. Spectrality and strong
symmetry have well-established roles in reconstructions
\cite{BMU14,BH20}. Our use of the Barnum--Hilgert classification
is sector by sector. It allows unrelated classical labels without
requiring a symmetry between them. Homogeneity and continuous
transitivity on pure states provide a different route to simple
Jordan systems \cite{BUW23}.

Deriving a statistical tensor space from probabilities has
precedents. Barrett \cite{Barrett07} uses commuting local
operations and determination of the global state by joint
fiducial probabilities (Assumptions 4 and 5), with valid
reduced states (Constraint 2), in an operational derivation
of a tensor rule (Theorem 1). Here \eqref{post:Ij} likewise
imposes local tomography at the level of records. What follows
from it, mass preservation, and D is \emph{linear} injectivity.
The common record in \eqref{post:Cc} gives the mass-preserving
map in the first place, even with redundant raw tests.

Pure marginals already imply bipartite factorization in the
maximal tensor product \cite[Lemma 3]{BBLW06}. The extremality
argument in Lemma~\ref{lem:products} works directly on slices
selected by raw outcomes. It starts with coexistence of
marginals, before positivity has been established for products
of arbitrary mathematical effects. The distinction matters
when the raw catalog does not exhaust the effect interval.

For comparison, Definition 46 of Ref.~\cite{BUW23} supplies
maps for products of states and effects before local tomography
is imposed in Definition 53. Lemmas 67--69 and 71 illustrate
consequences of those product conditions. The use of full
effect intervals in the proof of Theorem 54 imposes no
requirement to implement every effect. Our starting data give a raw joint test for each tuple of raw
tests. Extending that rule to signed linear combinations raises
the question of positivity on the whole dual cone. The face argument leading
to Eq.~\eqref{eq:equivalence} explains why single-input marginals
are sufficient in this geometry. Given the other hypotheses of
that equivalence, either formulation selects exactly the same
cones. The difference concerns what has to be checked on the
records.

Likewise, a dimension count has a substantial history in
reconstruction. A known qubit can constrain every system that
composes with it \cite{BW14}. A rule for composing propositions
with copies of themselves can constrain the field
\cite{Niestegge20LT}. A Jordan theory that also specifies local
dynamics can constrain ideals of a universal product even
without local tomography \cite{BGW20}. Here we can compare two
different inputs because the corner argument first locates
both in the \emph{same} simple sector of the root. An input of unknown type suffices at an anchor.
Even a type that never occurs in such a pair is covered
if a path of classical extensions connects it to an anchor.
The finite models in Sec.~\ref{sec:strength} exhibit this
difference at the level of registrations.

\subsection{Recent routes to matrices and correlations}

Arai, Ono, and Umekawa \cite{AOU26} use the entropy of primitive
intersubjective observables. For two quantum inputs their Theorem 1 relates saturation of
the entropy maximum to the standard or partially transposed
cone. Theorems 4 and 5 connect entropy regularity and capacity
saturation to spectral and Jordan structure. Especially close
is Theorem 6, which uses capacity saturation and third-order
regularity on a locally tomographic self-composite to characterize
local direct sums. Their Appendix F also relates products of
extreme effects, frames, and faces. In that theorem product states
and product effects are available, and the entropy hypotheses
can be placed on the composite alone. Our local corner result
likewise needs Jordan geometry only at the root. Our full
reconstruction retains D and S for every object, derives positive
effect products, and allows unlike partners. These distinctions
matter in both directions.

Ono and Umekawa \cite{OU26} ask a more extensive operational
question. Theorem S5.25 of their derivation does not itself use
retrodiction. It assumes the operational framework, local
tomography, symmetric state cones, and the maximal-cone
inclusion for every pair of systems. The operational
product states supply the minimal-cone inclusion. Their Lemma S5.27 and Propositions S5.29 and
S5.31 address trace structure, ranks of iterated composites,
and commuting embeddings. Our proofs of trace multiplication,
sector structure, and spatial coordinates answer closely related
mathematical questions for a single direct registration.
Lemma S5.33 and Propositions S5.34 and S5.35 of that work
go further in coordinating orientations using the structure
relating different composites. Their treatment extends to
channels and Petz recovery (S5.36 and S5.38). Our statistical
language has no such relations between processes.

A different choice is to take correlations themselves as the
primary subject. Cabello's Theorem 8 and Corollary 2 \cite{Cab26} use
plenitude of ideal correlations, Requirement T, conditions
(S1) and (S2), normalization, and noncontextual marginals
to characterize a commuting-operator correlation set.
The equality in Eq.~\eqref{eq:bellset} concerns a finite-dimensional
spatial set. A related probability completion treats several tasks
with specified statistical data \cite{Zhou}. Here we derive
the state and effect spaces that support those tasks. Retaining the distinction
between full records and their projections is essential in both
the steering and separability questions.

\subsection{What a registration leaves undetermined}\label{sec:limits}

The order of a matrix space leaves a choice of orientation
\cite{AS98}. Two examples show exactly where that freedom
matters. In both examples take full state spaces and separating
catalogs with the indicated joint tests. Both inputs are
nonclassical, so all participating types are covered
by the very registration under study.

\emph{Two fixed calibrations.} Take two full qubits and a full
four-dimensional Hilbert space at the root. In the chosen local
matrix coordinates register
\begin{equation}
 T(f\otimes g)=f\otimes g^\Tt .
 \label{eq:cm1}
\end{equation}
Transposition preserves positivity, mass, and unit. The joint
map is invertible, independent preparations have matrices
$\rho\otimes\sigma^\Tt$, and the second marginal is the
transpose of the usual second reduced state. Thus L, I, P, and
E hold. With D and S, Theorem~\ref{thm:equiv} gives C.
Choose the root state
$|\Phi^+\rangle=(|00\rangle+|11\rangle)/\sqrt2$.
If the two local matrix calibrations were both retained with
ordinary tensor responses, the unique matrix fitting all the
joint evaluations would be
$(|\Phi^+\rangle\langle\Phi^+|)^{\Tt_B}$.
It equals half the swap and has eigenvalues $-1/2,1/2,1/2,1/2$.
There is no state in those prescribed coordinates. One trusted
block can be retained since the transpose can be moved to the
other side by transposing the entire tuple.

\emph{Different sector tuples.} Give each party two qubit
sectors. Use ordinary products on three tuples and
Eq.~\eqref{eq:cm1} on the fourth. The four root blocks define
a valid composite by the converse of Theorem~\ref{thm:main}.
The relative signs of the two local orientations are
\begin{equation}
 \begin{pmatrix}+1&+1\\+1&-1\end{pmatrix}.
 \label{eq:cm2}
\end{equation}
By Appendix~\ref{app:trusted}, up to unitaries each local
sector can be transposed. This flips one row or one column.
Transposing a whole root block reverses both orientations there
and preserves their relative sign. Unitaries and permutations
of isomorphic sectors leave the product of all four signs
unchanged. It is $-1$, whereas common standard coordinates
require $+1$. Thus even freely rechoosing each local sector
once need not work for every tuple simultaneously.

Neither example changes the free Bell set. They explain why
Theorem~\ref{thm:flags} allows extra local dimensions and why
we specify what is held fixed in each task. The reconstruction
does not identify different ways of assembling a network, rule
out simulations that change the composition rules, or guarantee
the implementation of every mathematical test. Each object has finite statistical rank. The proof makes
no claim for a single infinite-dimensional system. R supplies
neither arbitrarily large reference systems nor the additional
assumptions needed for a theory of completely positive
dynamics. It also leaves measurement updates, physical
transformations, and the occurrence of individual outcomes
undetermined.

The clauses of C have separate mathematical content. For
example, restricting a pair of classical bits to mixtures
of $00$ and $11$ preserves conditioning and identification
but loses \eqref{post:Pm}. A full three-bit simplex with a joint
test reading only the first two bits and a root test reading
all three defeats \eqref{post:Ij} while retaining the
other clauses. For a failure of \eqref{post:Cc}, give each
input a single record with a fair binary outcome and let the
root be the segment joining perfectly correlated and perfectly
anticorrelated fair pairs. The marginals coexist and the joint
test separates that segment, yet conditioning at an endpoint
gives a deterministic outcome. In each example D and S hold
and R is vacuous. This distinction between the clauses gives
no proof of global minimality or of independence of spectrality
or symmetry in the covered class.

\section{Conclusion}\label{sec:conclusion}

A table of probabilities, a family of calibrated conditional
states, and a claim about the source itself retain different
information about one experiment. Their common mathematical
description follows here from assumptions about records and
their composition.

At finite statistical rank per object, decomposition and
symmetry give Jordan geometry. Composition turns coexistence
of marginals into the existence of independent products.
The faces on which local predictions are certain then fix the
trace pairing on products and give positivity for all products
of positive responses. Two independent nonclassical inputs
select complex matrix sectors for the participants. With
the additional coverage assumption R, this selection reaches
every object through finite paths of classical extensions.

The result includes classical labels, the Born pairing, and
tensor coordinates adapted to each sector tuple. It gives
exact finite-dimensional spatial Bell behaviors, steering with
one fully calibrated trusted block, and a single representation
of all source records that preserves and reflects full
separability for the specified partition. The same pairing
and order transport the seven static tasks without separate
physical postulates for each. Which mathematical tests can
be performed, how different experiments fit into a network,
and how physical records form or change remain open questions.

\section*{Methods and verification}
The reconstruction is analytic. Finite calculations in SymPy
and NumPy check the dimension identity, the finite coverage examples,
the two-setting experiment,
the representation with sector labels, and instances of the
static tasks. These checks supplement, but do not replace, the
general derivations in the text and appendices.

\section*{Data availability}
No experimental data were collected. The article contains
the analytical derivations. The accompanying source includes
two scripts in the \texttt{checks} directory. The script
\texttt{verify\_examples.py} reproduces the example calculations.
The script \texttt{verify\_project.py} checks the source and the
compiled document.

\section*{Author contributions and AI use disclosure}
The author formulated the physical questions and motivation,
set the design principles for a probabilistic reconstruction,
and guided successive reductions of the assumptions in the
probability environment. The author assessed the physical
meaning of the postulates, assigned their respective roles,
and directed the formulation of composition in terms of
observable probabilities. The author reconsidered which
composites must exist, selected and revised the proof strategy,
and determined the scope, limitations, and final formulation
of the reconstruction.

The tools used during manuscript preparation were
OpenAI ChatGPT, ChatGPT Work, and \mbox{OpenAI} Codex
(GPT-6). They assisted
with exploring mathematical approaches, developing proof
arguments, checking mathematical consistency and dependencies,
comparing the literature, drafting and editing the manuscript,
implementing example calculations, preparing vector figures,
and checking the typeset manuscript. The author guided the
scientific decisions throughout this process and is responsible
for the scientific content and conclusions of the article.

\appendix
\section{Faces, frames, and the trace}\label{app:faces}

We detail the Jordan facts behind Secs.~\ref{sec:geometry}
and \ref{sec:composites}. Use the spectral theorem, self-duality
of the cone of squares, and the Peirce decomposition
\cite{Faraut}. For a projection $b$, multiplication by $b$ in
the Jordan product is self-adjoint with possible eigenvalues
$0,1/2,1$. If $x=y^2$, then
$\ip{b}{x}=\ip{y}{b\circ y}$. Vanishing is equivalent to
$y$ lying in the zero space of this multiplication, the
subalgebra $J_1(\one-b)$. Thus $x$ belongs to that corner.
The converse follows by orthogonality. Expanding any positive
element $a$ in a frame shows that $\ip{a}{x}=0$ for $x\geq0$
is equivalent to $x$ lying in the corner complementary to the
support projection of $a$. In particular positive elements
pair to zero exactly when they are Jordan orthogonal.

Apply this to $a=\one-Q$ or $Q$ for an effect $Q$.
Its normalized faces at one and zero are the bases of the
corners belonging to those spectral values. An absent
eigenvalue gives an empty normalized face. For a projection
$e$, the interval $[0,e]$ lies in $J_1(e)$ and spans it, since
positive elements of this subalgebra are bounded by multiples
of its unit $e$. Its cone is self-dual for the restricted trace
pairing. Indeed the normalized corner is a face, so its atoms
are atoms of the whole and retain trace one.

An intermediate eigenvalue of an effect allows a small perturbation
in both directions along a spectral projection. Conversely, if a
projection $e$ is the average of two effects, both are bounded
by $2e$ and lie in its corner. Each is at most the corner unit
$e$, forcing equality. This proves the sharp-effect claim.
An effect certain on one atom and zero on a second puts them
in orthogonal spectral corners. Pairwise orthogonal atoms extend
to a Jordan frame by resolving the complementary projection.
The frame distinguishes itself, with unused outcomes merged
for a sublist. Finally the spectral resolution decomposes any
positive element with two nonzero frame entries into nonproportional
positive terms, leaving precisely the atom rays as extreme rays.

\section{Proof of the sector product rule}\label{app:sectors}

The local direct sums and Eq.~\eqref{eq:gram} give the orthogonal
decomposition $J_Z=\bigoplus_\lambda W_\lambda$. Choose complete
frames in every sector. Equation~\eqref{eq:product} identifies
$Q_\lambda$ with the sum of the product atoms for the matching
tuple. It is a projection. Normalized products supported on
that tuple give it value one. Products from all other tuples give
zero. The two spectral corners are orthogonal, and these products
together span $J_Z$. Hence $W_\lambda=J_1(Q_\lambda)$.
For $x\geq0$ the orthogonal component $x_\lambda$ pairs
nonnegatively with every positive element of the corner, so
$x_\lambda\geq0$ by corner self-duality. Thus
\begin{equation}
 C_Z=\bigoplus_\lambda (C_Z\cap W_\lambda).
 \label{eq:conesectors}
\end{equation}

Suppose a component has a nontrivial direct-sum projection $P'$
with positive complement. Every matching pure product lies on
an extreme ray, so $P'$ keeps it or annihilates it.
Fix atoms at all inputs but $i$. The remaining sector slice
is spanned by those products and is invariant under $P'$.
Insertion and the restricted marginal are positive inverse maps
on this slice. In fact the marginal of an element of $W_\lambda$
lies in $V_{i,\alpha_i}$ by linearity on spanning products,
and positivity puts it in $C_{i,\alpha_i}$. Pulling both projections
back splits the local sector unless one vanishes there.
The choice between keeping and annihilating is consequently
independent of the $i$th atom. Changing one input at a time
proves that the choice is constant on all matching pure products.
They span $W_\lambda$, a contradiction.

Restrict $T$ by first extending sector responses by zero and
then restricting to $W_\lambda$. The real direct-sum tensor
decomposition gives a bijection, and its unit goes to $Q_\lambda$.
The preceding marginal observation proves E on the restriction.
P follows by insertion. Equation~\eqref{eq:star} and
Theorem~\ref{thm:positive} applied to these restricted spaces give
both counts in Eq.~\eqref{eq:counts}. This completes the proof of
Proposition~\ref{prop:sectors}.

\section{Tensor coordinates from local swaps}\label{app:spatial}

Fix one complex sector tuple and abbreviate the sizes by $r_i$
and $r_\lambda=\prod_i r_i$. Choose preliminary Hermitian coordinates
for the inputs and the root. Let $p_{i,a}$ be the diagonal
rank-one projections and $Q_{i,a}=L_i(p_{i,a})$.
By Eq.~\eqref{eq:lifts} the joint eigenspaces selecting one
$a_i$ at each input are the one-dimensional ranges of the
corresponding product atoms.

Let $S_{i,a}$ be the Hermitian unitary interchanging vectors
$1$ and $a$ of the local basis, with $S_{i,1}=I$. The lift
$U_{i,a}=L_i(S_{i,a})$ is a Hermitian unitary by square
preservation. The identity
\begin{equation}
 SPS=2S\circ(S\circ P)-S^2\circ P
 \label{eq:triple}
\end{equation}
and Jordan multiplicativity give
$U_{i,a}Q_{i,1}U_{i,a}=Q_{i,a}$. Lifts on distinct inputs
commute by their common diagonalization. Starting with a unit
vector $|\boldsymbol{1}\rangle$ in the all-first eigenspace set
\begin{equation}
 |\av\rangle=\prod_i U_{i,a_i}|\boldsymbol{1}\rangle .
 \label{eq:swap}
\end{equation}
Each vector has norm one and the prescribed eigenvalues.
Distinct tuples give orthogonal vectors, and there are $r_\lambda$
tuples. Let $V$ map the standard tensor basis to this basis.

For a Hermitian response $f$ at $i$, the matrix element
$\langle\av|L_i(f)|\bv\rangle$ vanishes if the labels differ
anywhere else, by commutation with the other $Q_{j,a}$.
Otherwise all other swaps cancel, leaving
\begin{equation}
 [M_i(f)]_{a_i b_i}
 =\langle\boldsymbol{1}|U_{i,a_i}^\dagger L_i(f)U_{i,b_i}
 |\boldsymbol{1}\rangle .
 \label{eq:entry}
\end{equation}
Thus $V^\dagger L_i(f)V$ acts as $M_i(f)$ in slot $i$
and as the identity elsewhere. The real linear map $M_i$
is positive, unital, and injective. Equality of dimensions
$r_i^2$ gives surjectivity. If $M_i(f)\succeq0$, then
$L_i(f)\succeq0$. Testing it against products with arbitrary
$i$th state gives $f\geq0$. This proves inverse positivity.

Resolve an arbitrary $f_i$ in a local frame at each input.
Multiplying the sums in Eq.~\eqref{eq:lifts} selects the matching
product atoms, so $T(\bigotimes_i f_i)=\prod_i L_i(f_i)$.
We have proved
\begin{equation}
 V^\dagger T(\textstyle\bigotimes_i f_i)V
     =\bigotimes_i M_i(f_i).
 \label{eq:spatial}
\end{equation}
On states use the trace representatives of $(M_i^{-1})^*$ locally
and $V^\dagger sV$ on the root. Pairing against unit insertions
gives partial traces, and pairing against all simple tensors
gives the ordinary independent state product. The dagger denotes
complex conjugate transpose. These Hilbert space tensors are
over $\CC$.

\section{Preserving a trusted calibration}\label{app:trusted}

\subsection{Matching the given matrix coordinates}

A mass-preserving order isomorphism takes sector decompositions
to sector decompositions and transports distinguishing tests by
its inverse dual. Thus the sizes and labels of the trusted
sectors in each tuple can be matched to those in
Eq.~\eqref{eq:cal}. Write $\chi_{\lambda,B}$ for the adapted
state coordinates on the chosen sector and $\chi_{B,\beta}$
for the prescribed ones. Their relative transformation is
\begin{equation}
 A=\chi_{B,\beta}\chi_{\lambda,B}^{-1}
       :\Herm_{d_\beta}(\CC)\longrightarrow\Herm_{d_\beta}(\CC).
 \label{eq:A}
\end{equation}
It maps complete frames to complete frames. Spectral expansion
in a frame, with arbitrary real coefficients, gives
$\Tr[A(x)^2]=\Tr(x^2)$. By polarization $A$ preserves the
trace inner product, including transition probabilities on
rank-one projections. Wigner's theorem \cite{Geher} and real
linear spanning by these projections give
\begin{equation}
 A(x)=UxU^\dagger\quad\text{or}\quad A(x)=Ux^{\Tt}U^\dagger
 \label{eq:wigner}
\end{equation}
for a unitary $U$. In a scalar sector $A$ is the identity.
The transpose is in a fixed basis. Since $(A^{-1})^*=A$ in
trace coordinates, the same change applies to responses.

In the second case transpose the entire tuple state and the
responses of every factor in the product basis. Then, in either
case, conjugate the trusted factor by $U$. This preserves
positivity and all pairings. In particular the trusted coordinates
are those fixed before choosing the free measurements. Transposing only the trusted factor, even with the corresponding
transformation of its effects, need not preserve positivity of
the joint state. Transposing the entire tuple avoids this
obstruction.

\subsection{Both directions for assemblages}

For $k>0$ apply the labels of Eq.~\eqref{eq:flags} only to
the free inputs and insert the trusted sector into
$\Hil_B=\bigoplus_\beta\CC^{d_\beta}$ by its fixed inclusion.
Distinct tuple images are orthogonal on the free side.
The sum of the adjusted embedded blocks is positive of trace one.
The free effects are direct sums over tuples. Contracting them
and tracing out the free factors gives Eq.~\eqref{eq:assemblage}.
For a positive trusted response each term pairs nonnegatively
with it, since the tensor of its matrix with the free effect is
positive. Summing over the outcomes gives the fixed trusted
marginal. Pairing with every trusted response gives
Eq.~\eqref{eq:tau}, hence
$\sigma_{\av|\xx}=\chi_B(\tau_{\av|\xx})$.
For $k=0$ the one-input order isomorphism leaves just the
trusted record, with no extra labels.

Conversely, let a quantum realization give the specified
block-diagonal assemblage. If its state uses the full trusted
Hilbert space, pinch its trusted factor by the linear map
\begin{equation}
 \Delta_B(Y)=\sum_\beta P_\beta YP_\beta,
 \label{eq:pinch}
\end{equation}
where $P_\beta$ are the fixed sector projections. This operation
commutes with contraction on the free factors and leaves every
target conditional matrix unchanged. The state now belongs to
the standard direct-sum composite. Use the converse construction
of Sec.~\ref{sec:reverse} while keeping the trusted space,
responses, and calibration fixed.

\subsection{Local hidden states}

Fix a set $\Hil_{\rm cl}$ of normalized classical response tables
on the specified free-party grouping. One choice is the set of
products of separate stochastic responses. It need not be a
preparation menu of the free laboratories. The LHS condition is
existence of a representation
\begin{align}
 \tau_{\av|\xx}&=\sum_\mu q_\mu h_\mu(\av|\xx)s_\mu,
 \label{eq:lhs}\\
 h_\mu&\in\Hil_{\rm cl},\quad s_\mu\in K_B,\quad
 q_\mu\geq0,\quad\sum_\mu q_\mu=1.\nonumber
\end{align}
Applying $\chi_B$ to each hidden state gives a matrix
decomposition with identical probabilities. In reverse, first
apply $\Delta_B$ to each hidden matrix if necessary, then use
$\chi_B^{-1}$. Positivity and mass are preserved, so both
maps preserve membership and its failure. The same linear
maps commute with finite-dimensional integration for measurable
hidden variables if the task uses such mixtures. Keeping the
same domain and measure convention in the two descriptions
completes Theorem~\ref{thm:steering}.

\section{Two comparisons of probability distributions}\label{app:dist}

\subsection{Binary decisions}

Any decision based on a test $(e_a)$ and probabilities $t_a$ of
declaring $s$ given outcome $a$ is implemented mathematically by
$e=\sum_a t_a e_a$. Conversely, the test $(e,u_X-e)$ implements
the decision directly. Write $A=A_+-A_-$ for the positive and
negative parts of a Hermitian block matrix, and
$\|B\|_1=\Tr\sqrt{B^\dagger B}$. For $0\preceq E\preceq I$,
\begin{equation}
 \Tr EA\leq\Tr A_+=\tfrac12(\Tr A+\|A\|_1).
 \label{eq:positivepart}
\end{equation}
The support projection of $A_+$ attains equality. With
$A=\rho-\sigma$ the trace vanishes, and reversing the sign gives
the same maximum. With $A=\eta\rho-(1-\eta)\sigma$, add
$1-\eta$ to the maximum to get Eq.~\eqref{eq:helstrom}.
This includes both deterministic priors.

\subsection{Attaining the least overlap}\label{app:fidelity}

First suppose $\rho$ and $\sigma$ are invertible. The positive
block matrix
\begin{equation}
 L=\rho^{-1/2}\sqrt{\sqrt\rho\,\sigma\sqrt\rho}\,\rho^{-1/2}
 \quad\text{satisfies}\quad L\rho L=\sigma .
 \label{eq:fidelityL}
\end{equation}
For any test with matrices $E_a$, apply Hilbert--Schmidt
Cauchy--Schwarz to $\sqrt{E_a}\sqrt\rho$ and
$\sqrt{E_a}L\sqrt\rho$. It follows that
\begin{align}
 \sum_a\sqrt{\Tr(E_a\rho)\Tr(E_a\sigma)}
 &\geq\sum_a|\Tr(E_a L\rho)| \nonumber\\
 &\geq\Tr(L\rho)=\Tr\sqrt{\sqrt\rho\,\sigma\sqrt\rho}.
 \label{eq:overlapbound}
\end{align}
Choose a rank-one spectral refinement of $L$ within each block.
For each outcome the two matrices used above are proportional,
with factor equal to the corresponding eigenvalue of $L$. Both
inequalities are equalities. The final trace is the sum of the
singular values of $\sqrt\rho\sqrt\sigma$.

For singular inputs mix both states with the same weight
$\epsilon>0$ of $I/r_X$, then send $\epsilon$ to zero. Continuity
of the matrix square root gives the lower bound for \emph{each}
fixed finite test. To prove attainment take a sequence of
minimizing frame tests for the regularized states, ordered by
block. The product of the unitary groups of the blocks is
compact, so a subsequence of the diagonalizing bases converges.
The limiting frame test attains the bound by joint continuity.
This step avoids interchanging the limit with an infimum over
arbitrarily many outcomes.

\section{Joint measurements on one object}\label{app:joint}

Let the two marginal measurements be sharp. A positive
$G_{ab}\preceq E_a$ annihilates the kernel of the projection
$E_a$, so $G_{ab}=E_aG_{ab}=G_{ab}E_a$. Projections in one
test are pairwise orthogonal, since each of the other projections
is bounded by the first one's complement. Multiplying
$F_b=\sum_{a'}G_{a'b}$ on either side by $E_a$ therefore gives
$E_a F_b=G_{ab}=F_b E_a$. Conversely the products of commuting
projections give a joint test. In a simplex this construction
always works for sharp tests. More generally, classical tests
have the pointwise product of their response probabilities as
a joint test.

For the two unbiased qubit tests of Sec.~\ref{sec:joint}, the
marginals fix three of the four coefficients in the expansion in
$1,x,y,xy$. Thus the general joint candidate has real $c$ and
$\mathbf v\in\RR^3$ with
\begin{equation}
 G_{xy}=\tfrac14\big[(1+xyc)I+
 (x\mathbf a+y\mathbf b+xy\mathbf v)\cdot\boldsymbol\sigma\big].
 \label{eq:jointcandidate}
\end{equation}
Positivity requires both lengths
$\|\mathbf v\pm(\mathbf a+\mathbf b)\|_2$ to be at most
$1+c$ and both $\|\mathbf v\pm(\mathbf a-\mathbf b)\|_2$ to be
at most $1-c$. Taking half the distance between the two vectors
in each pair gives
\begin{equation}
 \|\mathbf a+\mathbf b\|_2\leq1+c,\qquad
 \|\mathbf a-\mathbf b\|_2\leq1-c .
 \label{eq:jointlengths}
\end{equation}
Adding gives Eq.~\eqref{eq:jointbit}. Conversely that equation
allows a $c$ between $\|\mathbf a+\mathbf b\|_2-1$ and
$1-\|\mathbf a-\mathbf b\|_2$. Setting $\mathbf v=0$ suffices.
For orthogonal axes the squared lengths of the two Bloch
vectors must therefore sum to at most one.

\section{Entropy at a prescribed mean}\label{app:gibbs}

Choose a complete rank-one spectral test of $H$ within its
blocks, with eigenvalues $h_k$ counted with multiplicity. Let
$z_k$ be the resulting probabilities in $\rho$, and set
$q_k=e^{-\beta h_k}/Z_\beta$. Equations~\eqref{eq:major}
and \eqref{eq:born} give
\begin{align}
 \hsp(s)-\beta h(s)
 &\leq\hsh(z)-\beta\sum_k z_k h_k\nonumber\\
 &=\log Z_\beta-\sum_{k:z_k>0}z_k\log(z_k/q_k).
 \label{eq:klbound}
\end{align}
The sum subtracted here is nonnegative, with equality only for
$z=q$, by $\log x\leq x-1$ applied to $q_k/z_k$. For the first
inequality write $z_k$ as a weighted average of the eigenvalues
of $\rho$ with weights given by squared basis overlaps. Both
row and column sums are one. Strict concavity of $-x\log x$
on $[0,1]$ forces every occupied entry in a given row of this
overlap matrix to pick the same eigenvalue, including possible
zero eigenvalues. Thus every chosen test vector belongs to one
eigenspace of $\rho$. Equality requires $\rho$ to be diagonal
in this basis, with diagonal $q$. That state exists by D and
Theorem~\ref{thm:main}, proving Eq.~\eqref{eq:gibbs} and
uniqueness even with degeneracies.

Differentiating $m(\beta)=-\partial_\beta\log Z_\beta$ gives
$m'(\beta)=-\Var_q(h_k)$. For a nonconstant score the derivative
is strictly negative. The limits of $m(\beta)$ at $-\infty$ and $+\infty$ are $h_{\max}$ and $h_{\min}$,
respectively. Every interior mean $m$ therefore determines a
unique multiplier, of either sign or zero, and the fixed-mean
optimum is $\log Z_\beta+\beta m$. For example, for scores
$0,\Delta$ with $\Delta>0$, the upper-level probability is
$m/\Delta$ and $\beta=\Delta^{-1}\log[(\Delta-m)/m]$.

At an endpoint positivity forces support on the corresponding
extreme eigenspace. Its unique maximizer is the normalized
projection onto that eigenspace, with entropy the logarithm of
its multiplicity. The same argument on the entire space gives
$I/r_X$ for the sole feasible mean of a constant score, with
every finite $\beta$ giving that state. Means outside the
spectral interval are infeasible.

\section{The pentagon on a fixed object}\label{app:pentagon}

It suffices for an upper bound to take a unit vector $\psi$
in a single sector. Mixed states average such expectations.
Form the Gram matrix $G$ of $v_i=P_i\psi$, let $A_5$ be the
pentagon adjacency matrix, and let $J_5$ have every entry one.
Then $\Tr G=S_5$, $\Tr(A_5G)=0$, and
\begin{equation}
 \Tr(J_5G)=\left\|\sum_i v_i\right\|^2
 \geq\left|\left\langle\psi,\sum_i v_i\right\rangle\right|^2
 =S_5^2 .
 \label{eq:gram5}
\end{equation}
Consider the matrix
\begin{equation}
 B=\sqrt5 I_5+c A_5-J_5,\qquad c=(5-\sqrt5)/2 .
 \label{eq:cert5}
\end{equation}
On the constant vector its eigenvalue is $\sqrt5+2c-5=0$.
On the four remaining Fourier modes the adjacency eigenvalues
are $2\cos(2\pi k/5)$, $k=1,\ldots,4$. Their minimum is
$-(\sqrt5+1)/2$, so the least eigenvalue of $B$ there is
$\sqrt5-c(\sqrt5+1)/2=0$. Consequently
\begin{equation}
 0\leq\Tr(BG)\leq\sqrt5 S_5-S_5^2 .
 \label{eq:bound5}
\end{equation}

In a three-dimensional subspace let $\psi=(0,0,1)^\Tt$,
$\cos^2\theta=1/\sqrt5$, $\varphi_i=4\pi i/5$, and take
\begin{equation}
 w_i=(\sin\theta\cos\varphi_i,\sin\theta\sin\varphi_i,
           \cos\theta)^\Tt .
 \label{eq:rays5}
\end{equation}
Set $P_i=w_iw_i^\dagger$. Neighboring inner products
vanish since
$\sin^2\theta\cos(4\pi/5)+\cos^2\theta=0$. Each overlap
probability is $1/\sqrt5$. Extend by zero on the remaining
dimensions and sectors. The state is actual, and the five
contexts can be included in the raw catalog in the reverse
construction of Sec.~\ref{sec:reverse}.

In a scalar sector at most two projections can equal one. In a
qubit sector a unit projection forces both its neighbors to be
zero and the remaining two projections to sum to at most $I$.
If all five projections have rank one, neighboring orthogonality
forces alternation between two rays, impossible on an odd
cycle. In the remaining case at least one projection vanishes.
Deleting it leaves a path of four vertices that can be paired
into two orthogonal pairs. Thus $\sum_i P_i\preceq2I$ in either
small dimension. Two nonadjacent copies of $I$ and three zeros
attain two on any object. This completes Eq.~\eqref{eq:pentagon}.

\bibliography{references}
\end{document}